\documentclass[aps,nofootinbib]{revtex4}

\usepackage{amsmath,amssymb,graphicx,float}
\usepackage{color}
\usepackage[normalem]{ulem}
\usepackage{mdframed}
\usepackage{subcaption}
\usepackage[utf8]{inputenc}
\usepackage{xurl}
\usepackage{booktabs}
\newcommand{\mathsym}[1]{{}}
\newcommand{\unicode}[1]{{}}
\usepackage{comment}
\usepackage{adjustbox}

\begin{document}

\title{How to cut a dendrogram: a GNN-based receipt}
\author{S. Calderaro$^{(1,2)}$, G. Lo Bosco$^{(2)}$, S. Miccich\`e$^{(1)}$}
\affiliation{$^{(1)}$ Dipartimento di Fisica e Chimica - Emilio Segr\`e, Universit\`a degli Studi di Palermo, Viale delle Scienze, Ed. 18, 90128, Palermo, Italy}
\affiliation{$^{(2)}$ Dipartimento di Matematica ed Informatica, Universit\`a degli Studi di Palermo, Via Archirafi 34, 90123, Palermo, Italy}
\date{\today}

\begin{abstract}

The main aim of the present work is to use Graph Neural Networks (GNNs) methodologies as a guide for the identification of the clusters within a hierarchical tree or dendrogram obtained from N timeseries in standard multivariate analysis. 

GNNs are a class of neural networks designed to operate on graph-structured data and can be used to learn node-specific embeddings starting from an initial distance measure used to construct a K-NN graph G, which serves as a structural prior. Such prior is constructed by aggregating the information about the first k neighbours of each node.

Our idea is to consider such k-NN graph G and partition it in communities by using a certain community detection algorithm. Our claim is that these communities drive the cluster structure in the corresponding hierarchical tree. We will illustrate the effectiveness of our claim by considering two datasets: an empirical dataset of hundred financial times series and a surrogate dataset of 100 timeseries with given correlation structure. We will also investigate what is the role of the timeseries finiteness in the detection of the dendrogram clusters.

\end{abstract}

\maketitle

\section{Introduction} \label{intro}

Multivariate timeseries analysis \cite{mardia} aims at investigating the correlation properties of the elements of a complex system for which we can measure a certain property over time. It has a direct relevance in the investigation of mesoscopic physical systems \cite{n01}, high energy physics \cite{n02}, information theory and communication \cite{n03, n04, n05}, investigation of microarray data in biological systems \cite{n06, n07, n08} and econophysics \cite{n09, n10, n11, n12, n13, n14, n15}. 

Multivariate timeseries analysis helps in answering to one main question. The latter regards the possibility of detecting groups of elements which are more similar to each other than they are to the elements of the rest of the system. i.e. clusters of elements. The detection of clusters is usually done by constructing a dendrogram or hierarchical tree \cite{mardia}, However, although the procedure for generating a dendrogram starting from a certain set of time.series is very well consolidated, the detection of clusters in the dendrogram is still debated. In practice, clusters are defined by cutting the hierarchical trees at a certain height corresponding to a specific similarity (or distance) level. The determination of such cut is absolutely arbitrary, although there exist a few attempts at giving some guidance for the determination of such cuts, as also discussed in \cite{SVHC}. 

Artificial intelligence (AI) methodologies are being ubiquitously used for a variety of different applications. Among such different things, we are interested in exploiting the capabilities of AI techniques as tools able to provide similarity measure of multivariate timeseries. In particular, we will devote our attention to a specific AI methodology: Graph Neural Networks (GNNs). GNNs are a class of neural networks designed to operate on graph-structured data. Unlike traditional neural networks, which typically process data represented in grid or vector formats, GNNs can effectively capture the complex relationships and dependencies present in graph data, where graphs are composed of nodes (representing entities) and edges (representing relationships between entities). GNNs operate by iteratively aggregating information from neighbouring nodes, allowing them to identify patterns and make predictions based on the underlying graph topology. For this reason we believe that GNNs are particularly useful for the investigation of  multivariate timeseries.

Recent studies have explored the use of GNNs for timeseries analysis by modeling each timeseries as a node in a graph and encoding pairwise relationships through graph edges. SimTSC \cite{zha2022towards} constructs a graph where nodes represent timeseries and edges are defined using Dynamic Time Warping (DTW), and trains a GNN in a semi-supervised setting to improve timeseries classification. LB-SimTSC \cite{xi2023lb} extends this framework by introducing an efficient graph construction strategy based on the LB\_Keogh lower bound, significantly reducing the computational cost while preserving similarity information. Other approaches, such as TimeGNN \cite{xu2023timegnn} focuses on learning temporal or inter-series dependencies through dynamic or attention-weighted graphs, primarily targeting forecasting or supervised learning tasks. Additionally, dynamic graph learning methods \cite{LI2023109423} aim to jointly learn node representations and graph structure during training, often relying on task-specific supervision.

In contrast to these approaches, our GNN approach is fully unsupervised and is explicitly designed to learn similarity-aware embeddings rather than optimize a classification or forecasting objective. An initial distance measure is used only to construct a K-NN graph G, which serves as a structural prior. The GNN is trained using a link prediction objective with negative sampling. By distinguishing observed edges from dynamically sampled non-existent edges, the model learns node embeddings that capture latent relational patterns among timeseries. These embeddings are then exploited to compute distance matrices and hierarchical clustering, enabling exploratory analysis of timeseries similarity without relying on labels or predefined similarity metrics during training.

Explainable AI (XAI) is a field of research that aims to make AI methodologies understandable and transparent to humans. It aims to clarify why AI models make certain decisions or specific predictions, especially in complex models. In recent years, several XAI approaches have been developed for GNNs including methods such as GNNExplainer \cite{ying2019gnnexplainer}, PGExplainer \cite{luo2020parameterized}, PGMExplainer \cite{vu2020pgm}, SubgraphX \cite{yuan2021explainability}, and GECo \cite{amato2026geco} which aim to identify the most relevant nodes, edges, or substructures driving a model’s predictions, or to generate counterfactual explanations by minimally perturbing the graph structure. However, these methods are primarily designed for supervised learning settings and focus on explaining individual predictions, such as node or graph classification outcomes. GNN approaches are usually complemented by clustering algorithms that aim at highlighting the presence of clusters of elements by  leveraging on the hierarchical relationships between them. Differently from community detection algorithms in complex network science, these clusters do not have a clear definition. 

The aim of the present work is twofold. On one side, starting from a certain set of timeseries, we want to use GNN as a guide for the identification of the clusters within a hierarchical tree or dendrogram obtained from such timeseries. Our idea is to consider the k-NN graph G, which serves as a structural prior, and partition such network in communities by using a certain community detection algorithm. Our claim is that these communities drive the cluster structure in the corresponding hierarchical tree. We therefore move the problem of cutting a dendrogram obtained with standard multivariate analysis into the problem of cutting the dendrogram obtained as the final output of the application of the GNN approach. We will illustrate the effectiveness of our claim by considering two datasets: an empirical dataset of 500 financial times series and a surrogate dataset of 100 timeseries with given correlation structure. We will also investigate what is the role of the time serie finiteness in the detection of the dendrogram clusters.

The second aim of our investigation is a byproduct of the above. We can make the clusters observed in dendrograms obtained by using  GNN methodologies understandable and transparent to humans by linking them to the topological properties of the k-NN graph G. We believe that this is a simple, although clear cut, approach that very well fits within the XAI attempts.

The paper is organized as follows: In section \ref{methods} we illustrate the classical multivariate and the GNN methodologies used in the analysesse we are presenting. in section \ref{alldata} we report on both the empirical data and the methodology we will use to generate surrogate data. The results of our investigations will be presented and discussed in section \ref{results}. We will draw our conclusions in section \ref{concl}.
 
\section{Similarity and Dissimilarity Measures}  \label{methods}

\subsection{Classical Similarity measures}  \label{corr}

Multivariate Analysis deals with observations on $N>1$ variables that show some inherent interdependence amongst them. In the simplest case, the $i$-th variable is represented by a numerical array $V_i=\{ v_{i,1}, v_{i,2}, \cdots v_{i,T}\}$ of length $T$.  The interdependence is measured by introducing a similarity (or dissimilarity) measure among pairs of such arrays. 

A typical similarity measure is the Pearson correlation coefficient defined as:
\begin{eqnarray}
                           \rho_{ij}^{(P)}={{\langle V_i V_j \rangle - \langle V_i \rangle \langle V_j \rangle} 
                                           \over 
                                           {\sqrt{\langle |V_i -\langle V_i \rangle |^2 \rangle} \, \sqrt{ \langle |V_j - \langle V_j \rangle|^2\rangle}}}
                          \qquad {\rm{with}} \, \,
                          \langle V_i \rangle = {1 \over T} \, \sum_{k=1}^T v_{i,k}                 \label{pearson}
\end{eqnarray}
Its values lie in the domain $[-1, +1]$, positive values indicating correlations amongst data, negative values indicating anti-correlation and 0 indicating that the two vectors are independent the one from the other. Starting from $\rho_{ij}$ we can construct a dissimilarity measure or distance by simply considering $d_{ij}^{(Pn) }=\sqrt{2 \, (1 - \rho_{ij})}$ or $d_{ij}^{(Pl)}=1 - \rho_{ij}$, see Ref.  \cite{mardia}..

A typical dissimilarity measure is the Euclidean distance defined as:
\begin{eqnarray}
                          d_{ij}^{(E)}=\sqrt{\sum_{t=1}^{T} (v_{i,t} -v_{j,t})^2}
\end{eqnarray}
that generalizes the usual distance between 3-D vectors to the case of vectors with $T$ components. Such distance takes values in the positive real axis.


It is worth mentioning that these are just a few examples taken out of a plethora of (dis-)similarity measures that can be considered depending on the nature of the variables one is dealing with.

\subsection{Deep Learning graph-based approach}  \label{GNN}

Another approach developed for measuring the similarity amongst multivariate timeseris is based on Graph Neural Networks (GNNs). GNNs are neural networks designed to work with graph-structured data, where information is not only tied to individual objects (nodes) but also to the relationships between them (edges).

In this framework, each node in the graph represents an available timeseries, while edges encode the euclidean distance between them. The model updates the representation of each node by combining information from its neighbouring nodes with its own features. This allows the network to capture both the characteristics of individual timeseries and the overall structure of the graph. When experiments are conducted across multiple timeseries, all timeseries are integrated into a single graph $G$, and the GNN is used to learn node representations (embeddings) that can then be used for clustering.

Intuitively, a GNN works through two main steps:
\begin{enumerate}
\item Aggregate: each node collects information from its neighbouring nodes. Think of it like a person gathering advice or opinions from their friends.
\item Combine: the node updates its own representation by combining the aggregated information from neighbours with its own features. In other words, the node decides how much of the “advice from friends” to incorporate into its own knowledge.
\end{enumerate}
The rationale behind these steps is to allow each node to improve its own understanding by taking into account the features of its neighbours, while still retaining its original information. By repeating this process across multiple layers, each node gradually integrates information from a larger portion of the graph, effectively “learning from its wider community” and capturing both local and global patterns.
This process is repeated for multiple layers, allowing each node to gradually incorporate information from a larger portion of the graph. The main outcome of the methodology is a learned succinct representation (node embedding) of each time series that will be adopted by a generic clustering algorithm such as the hierarchical one

For our implementation, we use a combination of two widely used architectures: Graph Convolutional Networks (GCN) \citep{kipf2017semisupervised}: these update a node’s representation by averaging information from its neighbors, followed by a linear transformation and a non-linear activation, and GraphSAGE \citep{hamilton2017inductive}: this generalizes GNNs by learning an aggregation function from neighbors rather than using a fixed average. For each node, a set of neighbors is sampled, their features are aggregated (e.g., by mean or max pooling), and then combined with the node’s own features. Before describing the procedure we have used for the GNN training, it is necessary to explain how the graph was constructed. Starting from the set of timeseries, we compute a pairwise distance matrix $D$ where each $D_{ij}$ is the Euclidean distance between the timeseries. For establishing the graph topology, we used a k-Nearest Neighbors (k-NN) approach consisting of connecting each timeseries only with its $k$ most similar neighbors. The resulting graph is defined as $G=(V,E,X)$, where $V$ is the set of nodes (the timeseries), $E$ is the set of edges (the similarity relationships between the timeseries), and $X \in \mathbb{R}^{\lvert V \rvert \times T }$ where $T$ denotes the dimensionality of the timeseries. The GNN takes as input $X$ and $E$ and produces a refined embedding matrix $Z \in \mathbb{R}^{\lvert V \rvert \times d}$ where $d$ is the embedding size. For the model training, we employed an unsupervised approach using a link prediction objective function. Let $E^{+}$, the set of observed edges, and $E^{-}$, the set of non-existing ones, for each pair of nodes, the model computes a similarity score $s_{ij}= z_i z_j{^\top}$ where $z_i$ and $z_j$ are the corresponding embeddings. During the training, the negative edges are sampled by pairing each node with randomly selected non-neighbor nodes, ensuring a balanced and diverse set of training examples. The loss function is defined as:
\begin{eqnarray}
	\mathcal{L} = - \sum_{(i,j) \in E^{+}}{\log{\sigma(s_{ij})}} - \sum_{(i,j) \in E^{-}}{\log{1-\sigma(s_{ij})}}
\end{eqnarray}
where $\sigma(\cdot)$ represents the Sigmoid function. The first term encourages connected nodes to have similar embeddings, while the second term penalizes high similarity between unconnected nodes. Minimizing this loss leads to an embedding space that faithfully reflects the structure of the graph.  To improve generalization and training stability, the architecture includes batch normalization \citep{ioffe2915batch}, residual connections, and dropout layers, and is trained using the Adam optimizer \citep{kingma2014auto} with an early stopping strategy, for a maximum of 50 epochs. Finally, once the GNN has learned the node embeddings, these representations are used for the subsequent clustering. From now on, we indicate GNN clustering as an approach that uses a specific clustering algorithm using the representation learned by the GNN.

\subsection{Dendrogram-based techniques}  \label{HT}

A widespread unsupervised approach used to detect the information associated to any (dis-)similarity matrix is given by the hierarchical clustering analysis.  Hierarchical clustering (HC) is a popular data analysis procedure grouping elements of a set into a hierarchy of clusters \cite{1}. It is widely used in many research fields. Examples include computational biology  \cite{2}, genomics  \cite{3}, neuroscience \cite{4, 5, 6}, psychology  \cite{7}, finance  \cite{8, 9, 10} and economics  \cite{11}, as well as social sciences  \cite{12,13}. 

Consider a set of $n$ objects and suppose that a similarity measure, see above section \ref{corr} , between pairs of elements is defined. The hierarchical clustering methods allow to hierarchically organize the elements in clusters. The result of the procedure is a rooted tree also called {\em{dendrogram}} that gives a quantitative description of the clusters thus obtained. 

A large number of hierarchical clustering procedures can be found in the literature \cite{27,attipolacchi}, We will here devote our attention to the Average Linkage Cluster Analysis (ALCA).

The Average Linkage Cluster Analysis is a hierarchical clustering procedure \cite{27} that can be described by considering either a similarity or a distance measure. Here we consider the distance matrix D. The following procedure performs the ALCA giving as an output a rooted tree and an ultrametric matrix $D^{<}$ of elements $d_{ij}^<$:
\begin{enumerate}
\item Set T as the matrix of elements such that T= D.
\item Select the minimum distance $t_{hk}$ in the distance matrix T. Note that after the first step of construction $h$ and $k$ can be simple elements (i.e. clusters of one element each) or clusters (sets of elements).
\item Merge cluster $h$ and cluster $k$ into a single cluster, say $h$. The merging operation identifies a node (also called clade) in the rooted tree connecting clusters $h$ and $k$ at the distance $t_{hk}$. Furthermore to obtain the ultrametric matrix it is suﬃcient that $\forall i \in h$ and $\forall j \in k$ one sets $d_{ij}^<=d_{ji}^<=t_{hk}$.
\item Redefine the matrix T:
\begin{eqnarray}
                                   \left \lbrace 
                                                      \begin{aligned}  
                                                                             &  t_{hj}={{N_h t_{hj}+N_k t_{kj}}\over{N_h+N_k}} {\rm{\, if \, j\ne h \, {\rm{and}} \, j \ne k}} \\
                                                                             & \\
                                                                             &   t_{ij}=t_{ij} {\rm{\, \, otherwise}}
                                                       \end{aligned}
                                  \right.                                          
\end{eqnarray}
where $N_h$ and $N_k$ are the number of elements belonging respectively to the cluster $h$ and to the cluster $k$. Note that if the dimension of $T$ is $m \times m$ then the dimension of the redefined $T$ is $(m-1) \times (m-1)$  because of the merging of clusters $h$ and $k$ into the cluster $h$.
\item If the dimension of T is bigger than one then go to step 2 else Stop.
\end{enumerate}

The algorithm can be easily adapted for working with similarities instead of distances. It is just enough to exchange the distance matrix D with a similarity matrix (for instance the correlation matrix) and replace the search for the minimum distance in the matrix T in point 2 of the above algorithm with the search for the maximal similarity. It is worth noting that the ALCA can produce diﬀerent hierarchical trees depending on the use of a similarity matrix or a distance matrix.

Once a dissimilarity (or similarity) measure between elements is defined, and a clustering procedure is selected, the hierarchical clustering algorithm is fully defined. The algorithm is deterministic and provides a hierarchical tree (or dendrogram) as an output. However, the generation of a dendrogram does not mean that one also obtains a parsimonious hierarchical nested partition as an output of the HC. Historically, the simplest and most popular way to obtain a partition from a hierarchical tree was to cut the dendrogram at a fixed dissimilarity (or similarity) value. With this simple approach, such a cut defines the composition of clusters. They are selected by considering the groups of elements linked in the tree at a dissimilarity value smaller than the threshold value. 


\section{Data} \label{alldata}

\subsection{Empirical Data} \label{data}

Let us consider a set of 100 highly capitalized stocks traded at NYSE in 1995-2003.  Such data are taken from the Trades and Quotes (TAQ) dataset maintained by NYSE \cite{NYSE}. In particular,  the list of considered stocks and associated metadata is given in Appendix \ref{stocksnyse}. For each stock and for each trading day we consider the timeseries of stock prices recorded transaction by transaction. Since transactions for different stocks do not happen simultaneously, we divide each trading day, lasting $6^h 30'$, into intervals of length $\tau$. For each trading day, we define $N_\tau$ intraday stock price proxies $p_i(t_k )$ of asset $i$, with $k = 1, \cdots , N_\tau$. The proxy is defined as the transaction price detected nearest to the end of the interval. This is one possible way to deal with high-frequency financial data \cite{Dacorogna2001}. By using these proxies, we compute the price returns:
\begin{eqnarray}
                              r_i(t) = \ln p_i(t) - \ln p_i(t - \tau) \label{returns}
\end{eqnarray}
at time-horizons $\tau$. The time-horizon used is $\tau=390$ minutes. In fact, data considered here are daily (open-to-open) data. Each volatility timeseries contains $T=2262$ records. 

\subsection{Surrogate Data} \label{surrdata}
We consider a multiplicative Gaussian model for generating correlated observations in a high-dimensional setting. Let \( Y \in \mathbb{R}^{p \times T} \) denote the data matrix, where \( p \) is the number of variables and \( T \) the number of independent samples. The data-generating process is defined as
\begin{equation}
	Y = LX, \qquad X_{ij} \sim \mathcal{N}(0,1),
\end{equation}
where \( L \in \mathbb{R}^{p \times p} \) is a deterministic loading matrix. Equivalently, letting \( C \in \mathbb{R}^{p \times p} \) denote a prescribed population correlation matrix such that \( C = LL^\top \) (e.g., via Cholesky factorization), the model generates samples from a multivariate Gaussian distribution with covariance structure \( C \). Under this formulation, the empirical covariance matrix is given by
\begin{equation}
	E = \frac{1}{T} YY^\top = \frac{1}{T} LXX^\top L^\top,
\end{equation}
which converges almost surely to \( C \) as \( T \to \infty \), ensuring asymptotic recovery of the target second-order structure.

The population correlation matrix \( C \) is constructed to encode a hierarchical block structure. The \( p \) variables are partitioned into \( B \) disjoint groups, such that \( p=100 \). We first define a global equicorrelation level \( \rho \in [0,1] \), inducing \( C_{ij} = \rho \) for all \( i \neq j \). To introduce modular structure, intra-block dependencies are strengthened by a second parameter \( \gamma^2 \), leading to
\begin{equation}
	C_{ij} =
	\begin{cases}
		1, & i=j, \\
		\gamma^2, & i \neq j \ \text{and} \ i,j \ \text{belong to the same block}, \\
		\rho, & \text{otherwise}.
	\end{cases} \label{surro}
\end{equation}

This construction yields a block-equicorrelation matrix in which within-cluster correlations are controlled by \( \gamma^2 \), while inter-cluster dependencies are governed by \( \rho \). The structure can be interpreted as a simplified hierarchical latent-factor model, where each block shares a common latent source of variation.

For arbitrary choices of \( (\rho, \gamma^2) \), the resulting matrix \( C \) is not guaranteed to be positive semidefinite. To enforce validity, we apply an eigenvalue correction procedure. Let \( C = V \Lambda V^\top \) denote the spectral decomposition of \( C \). We regularize the spectrum by thresholding negative eigenvalues:
\begin{equation}
	\Lambda_{ii} \leftarrow \max(\Lambda_{ii}, \varepsilon),
\end{equation}
where \( \varepsilon > 0 \) is a small constant. The corrected matrix is reconstructed as
\begin{equation}
	C \leftarrow V \Lambda^{+} V^\top.
\end{equation}

To preserve unit diagonal and ensure proper correlation normalization, we rescale entries as
\begin{equation}
	C_{ij} \leftarrow \frac{C_{ij}}{\sqrt{C_{ii} C_{jj}}}.
\end{equation}

This guarantees that \( C \) is symmetric, positive semidefinite, and properly normalized.

Given a valid correlation matrix \( C \), we compute its Cholesky decomposition \( C = LL^\top \) and generate synthetic data by sampling \( X \in \mathbb{R}^{p \times T} \) with i.i.d. standard Gaussian entries. The final dataset is obtained as \( Y = LX \), ensuring that each column satisfies \( Y_{k} \sim \mathcal{N}(0, C) \) for \( k = 1,\dots,T \).

Finally, each variable is assigned a deterministic label corresponding to its block membership, providing ground-truth community structure for downstream analysis. This synthetic framework is well-suited for benchmarking covariance estimation, clustering, and dimensionality reduction methods in high-dimensional settings with known modular structure.

\section{Results} \label{results}

\subsection{Empirical data} \label{EMPres}

\begin{figure}[H]
\begin{center} 
             \includegraphics[scale = 0.65]{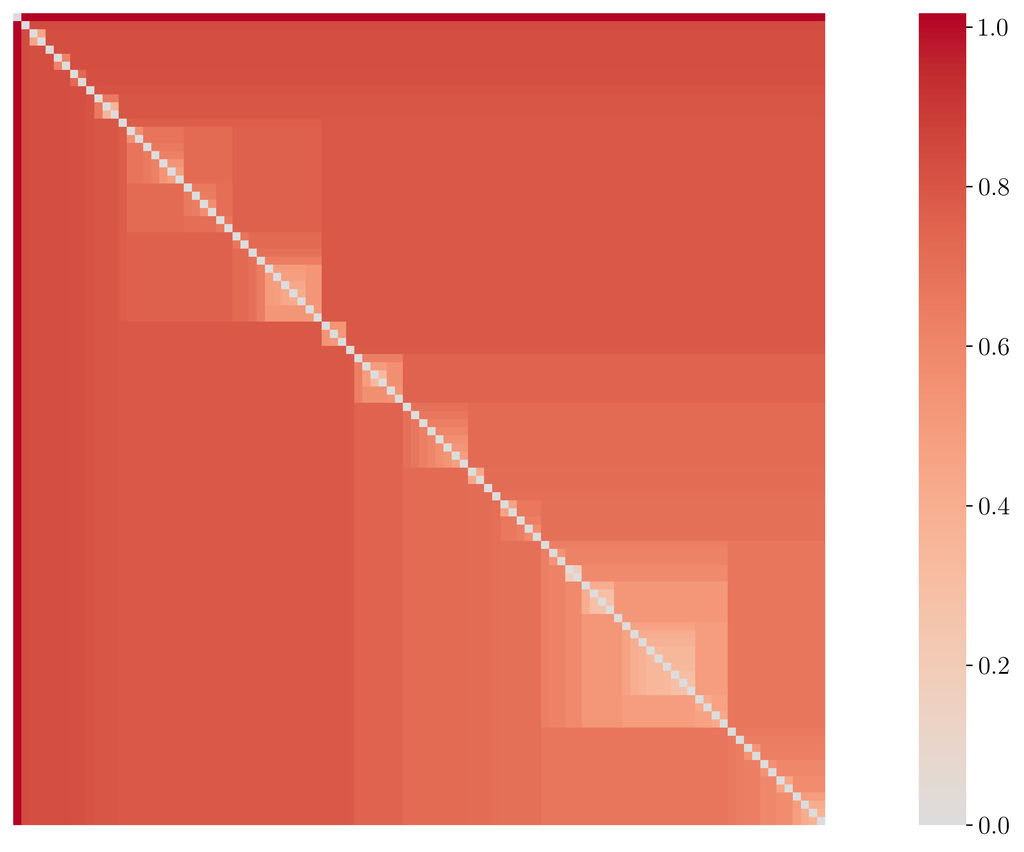} 
             \includegraphics[scale = 1.35]{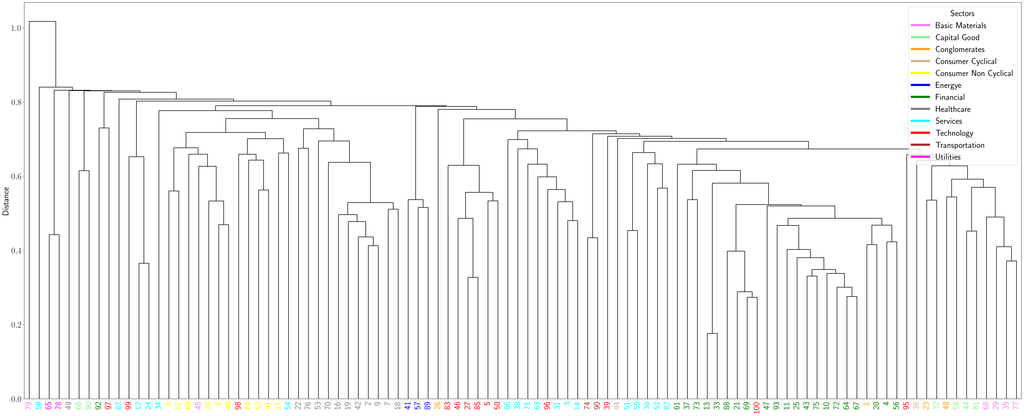} 
             \caption{(Color online) Clustering results for the return series using average-linkage hierarchical clustering based on the Pearson correlation distance. The left panel shows the ultrametric matrix reordered according to the dendrogram, whereas the right panel shows the corresponding dendrogram, where the leaf labels are colored according to the economic sector.}   \label{rendPEARSmat} 
\end{center}
\end{figure}

As a first investigation we consider the correlation matrix obtained using the methodology of section \ref{corr}. In the left panel of Fig. \ref{rendPEARSmat} we show the contour-plot of the correlation matrix where elements are rearranged according to the ordering of the average linkage hierarchical tree obtained using the methodology of section \ref{HT} and shown in the right panel. The hierarchical structure is evident in the dendrogram, although the clades are so close to each other that the correlation matrix shown in the left panel does not very efficiently show the detected hierarchical structure. Dendrogram leaves are coloured according to the economic sector of each stock, as given by the metadata of Appendix \ref{stocksnyse}.

\begin{figure}[H]
\begin{center} 
             \includegraphics[scale = 0.65]{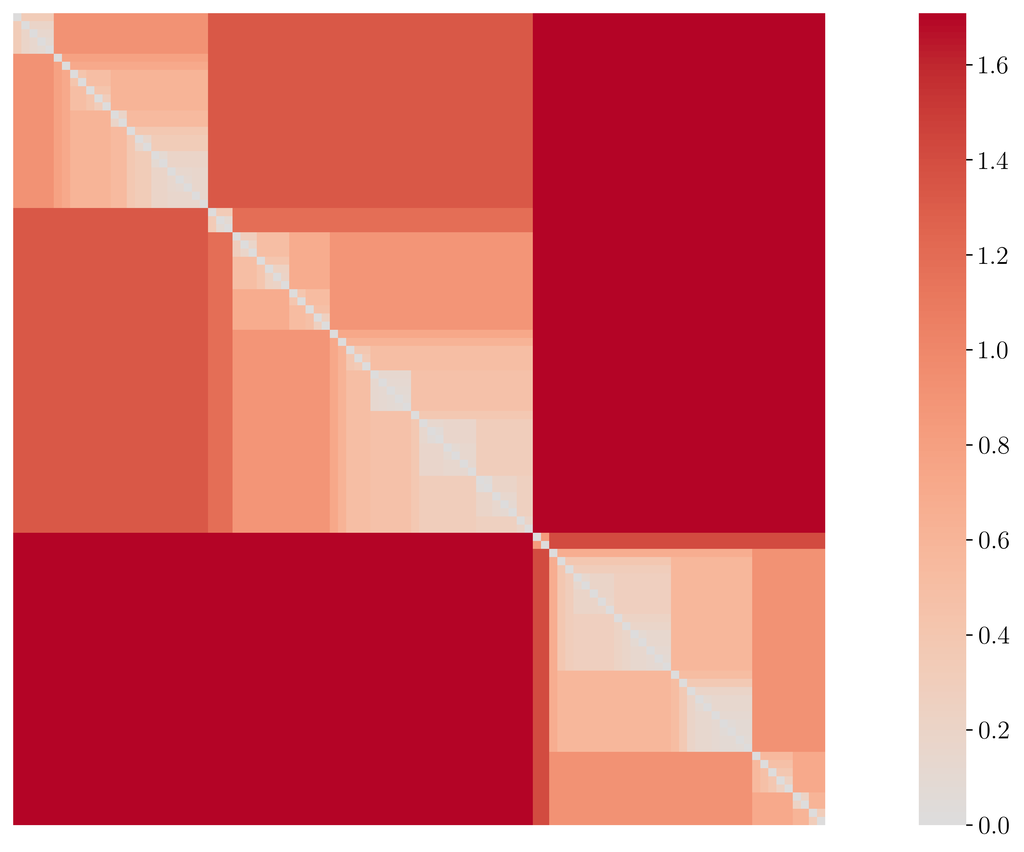} 
             \includegraphics[scale = 1.35]{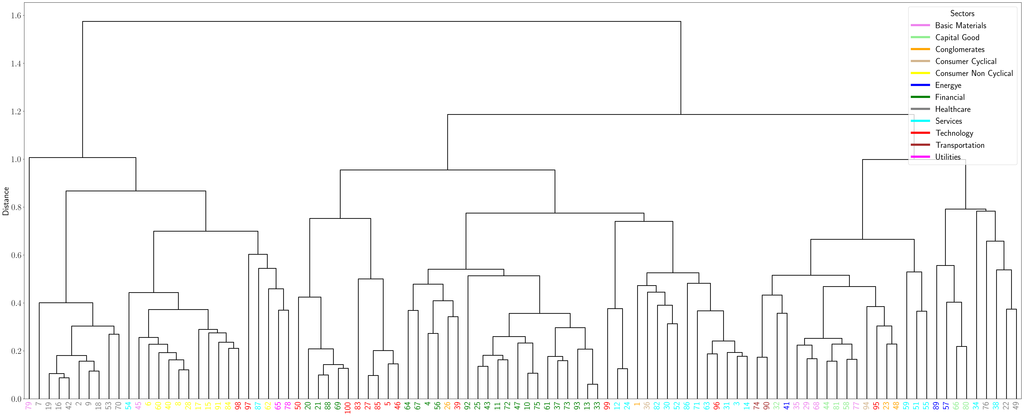} 
             \caption{(Color online) Clustering results for the return series using the GNN ALCA with k=5 employing the Euclidean distance,. The left panel shows the ultrametric matrix reordered according to the dendrogram, while the right panel shows the corresponding dendrogram, where the leaf labels are colored according to the economic sector.}   \label{rend3GNNmat} 
\end{center}
\end{figure}

As a second investigation we consider the correlation matrix obtained using the GNN ALCA methodology of section \ref{GNN}, i.e.  ALCA carried out using GNN-learned representations for timeseries data. In the left panel of Fig. \ref{rend3GNNmat} we show the contour-plot of the correlation matrix where elements are rearranged according to the ordering of the average linkage hierarchical tree shown in the right panel. The hierarchical structure of the correlation matrix is clearly visible, featuring two large clusters that are then hierarchically fragmented in smaller ones, as shown in the dendrogram. The dendrogram shows the same color code of Fig. \ref{rendPEARSmat}. Such dendrograms is characterized by the fact that clades are more differentiated with respect to the above case, and this results in a correlation matrix (left panel) that clearly replicates the hierarchical structure detected by the dendrogram. The fact that clades are so differentiated might depend by the fact that GNN, based on nonlinear transformations, probably amplificates  small differences among correlations even if they are small.

Let us now consider the the normalized inner product of Frobenius defined as:
\begin{eqnarray}
                            \rho_{ij}={{tr \bigl(M_i \, M_j^t \bigl)}
                                            \over
                                           {|| M_i || \, ||_F M_j ||_F}} \qquad || M_i ||_F=\sqrt{\sum_{k=1}^n \sum_{\ell=1}^n {{m_{k\ell}^{(i)}}}^2}=\sqrt{tr \bigl( M_i M_i^t\bigl)} \label{frob}
\end{eqnarray}
where the superscript $t$ stands for the {\em{transpose}} matrix operation and the $tr$ symbol indicates the {\em{trace}} matrix operation. It is worth mentioning that $tr \bigl( M_i M_j^t \bigl) =\sum_{r=1}^n \sum_{s=1}^n m_{rs}^{(i)} m_{rs}^{(j)}$, which indicates that the Frobenius inner product essentially involves the sum of the two matrix elements taken in the same position. 

We obtain that the inner product of Frobenius between the subdominant correlation matrix of Fig. \ref{rendPEARSmat} and the subdominant correlation matrix of Fig. \ref{rend3GNNmat} is equal to 0.962, thus showing that the two dendrograms, although seemingly different to the eye, are indeed carrying the same information.

\begin{figure}[H]
\begin{center} 
             \includegraphics[scale = 0.22]{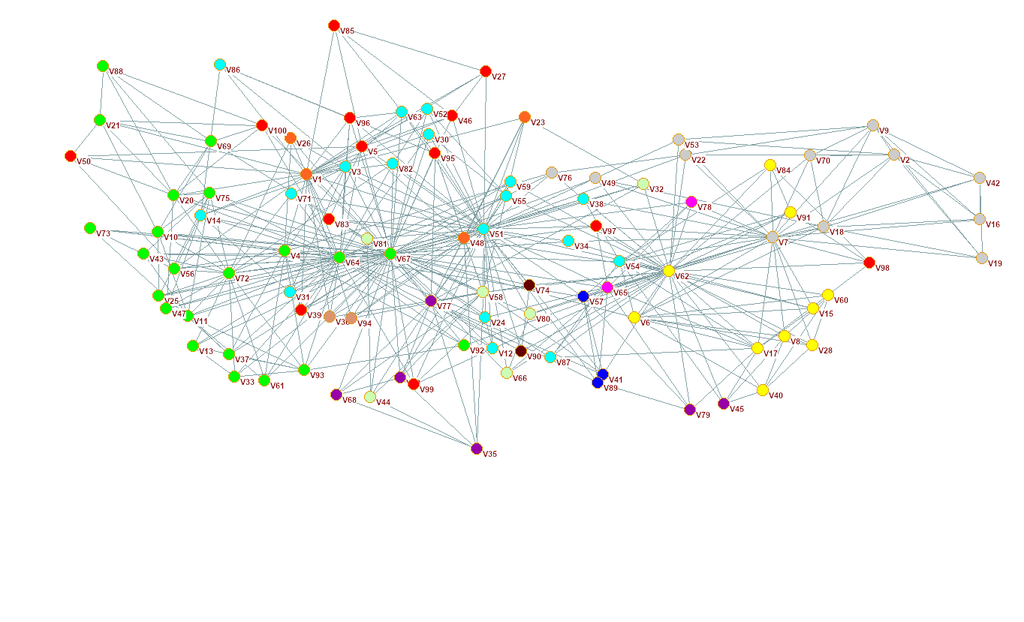} 
             \includegraphics[scale = 0.30]{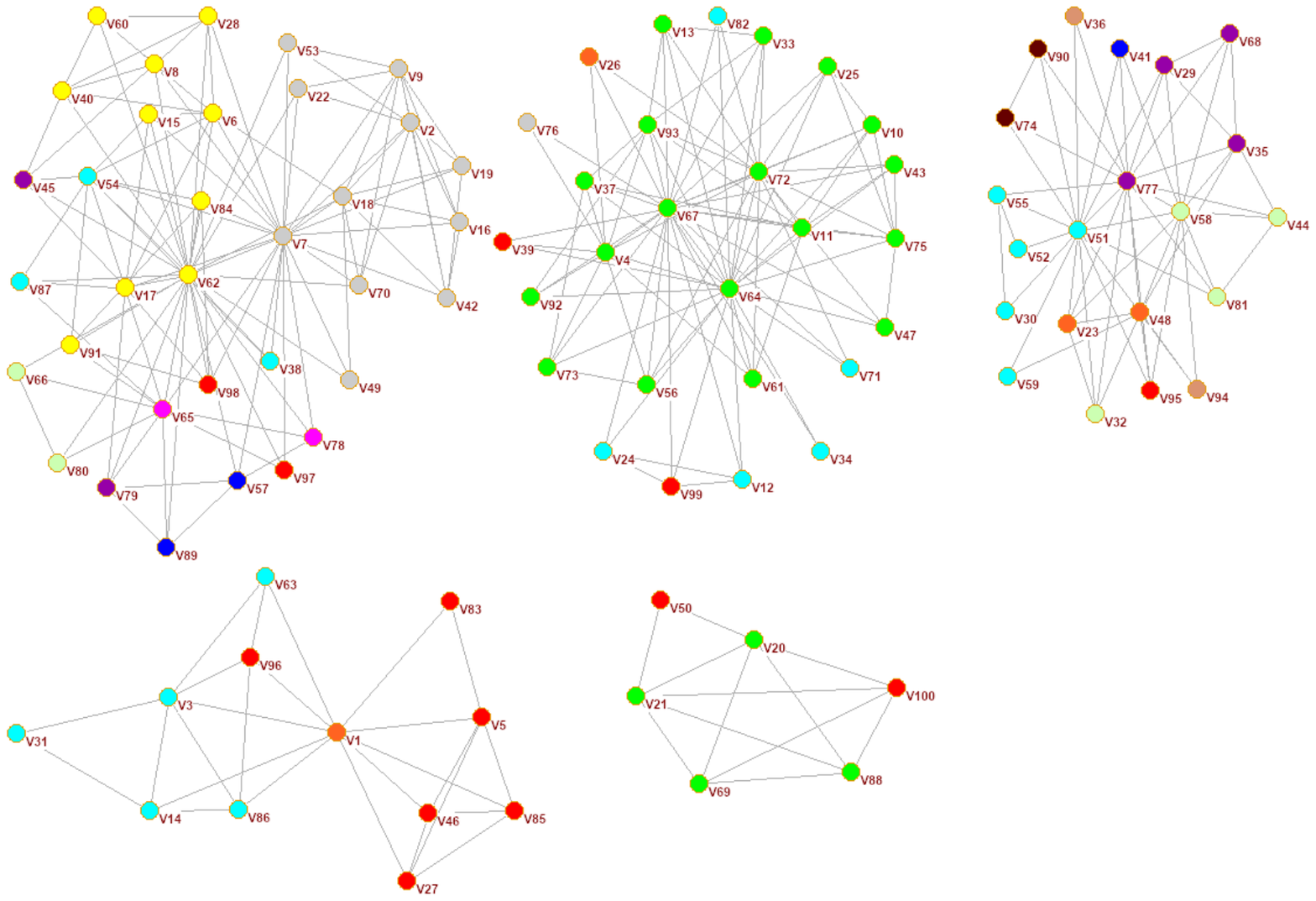} 
             \caption{(Color online) KNN graph G with k = 5 used to train the GNN (left panel) and its partition into communities obtained using the Leiden community detection algorithm (right panel). Each node represents a timeseries and is coloured according to its economic sector.}   \label{rend3GNNnet} 
\end{center}
\end{figure}

In the left panel of Fig. \ref{rend3GNNnet} we show the network that is constructed by aggregating the information on the first $k=5$ nearest neighbouring nodes and provides the node representations (embeddings) that ìs  then used for the clustering procedure leading to Fig. \ref{rend3GNNmat}. The network nodes are coloured according to the economic sector of each stock, as for the dendrogram leaves. One can clearly see that such network seem to be structured  into two large groups of nodes. Indeed, such network can be partitioned using any community detection algorithm. In the right panel of Fig. \ref{rend3GNNnet} we show the partitioning obtained by using the Leiden community detection algorithm \cite{leiden}. One can see that many of the obtained communities are representative of specific economic sectors.

\begin{figure}[H]
\begin{center} 
             \includegraphics[scale = 0.25]{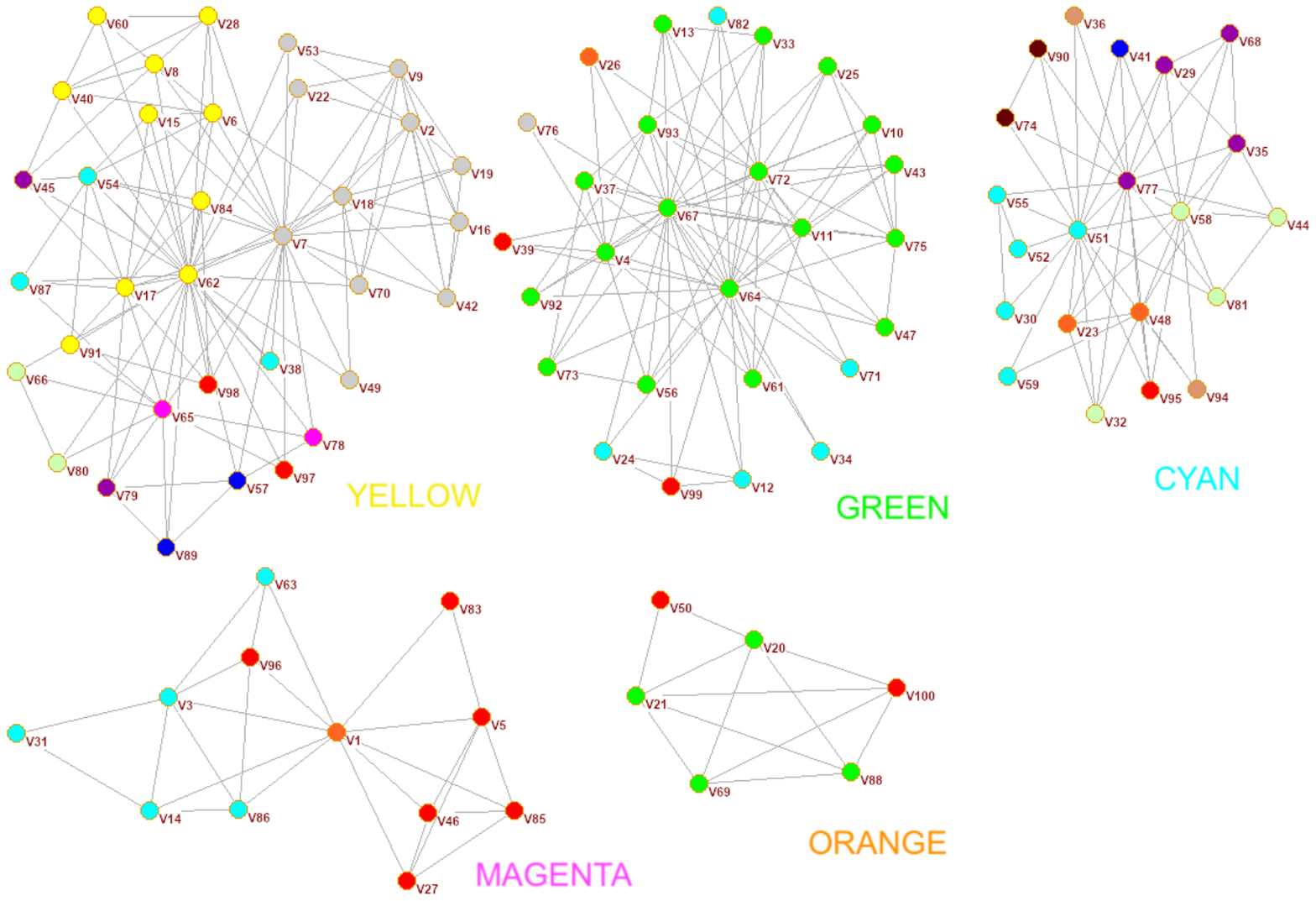} 
             \includegraphics[scale = 0.32]{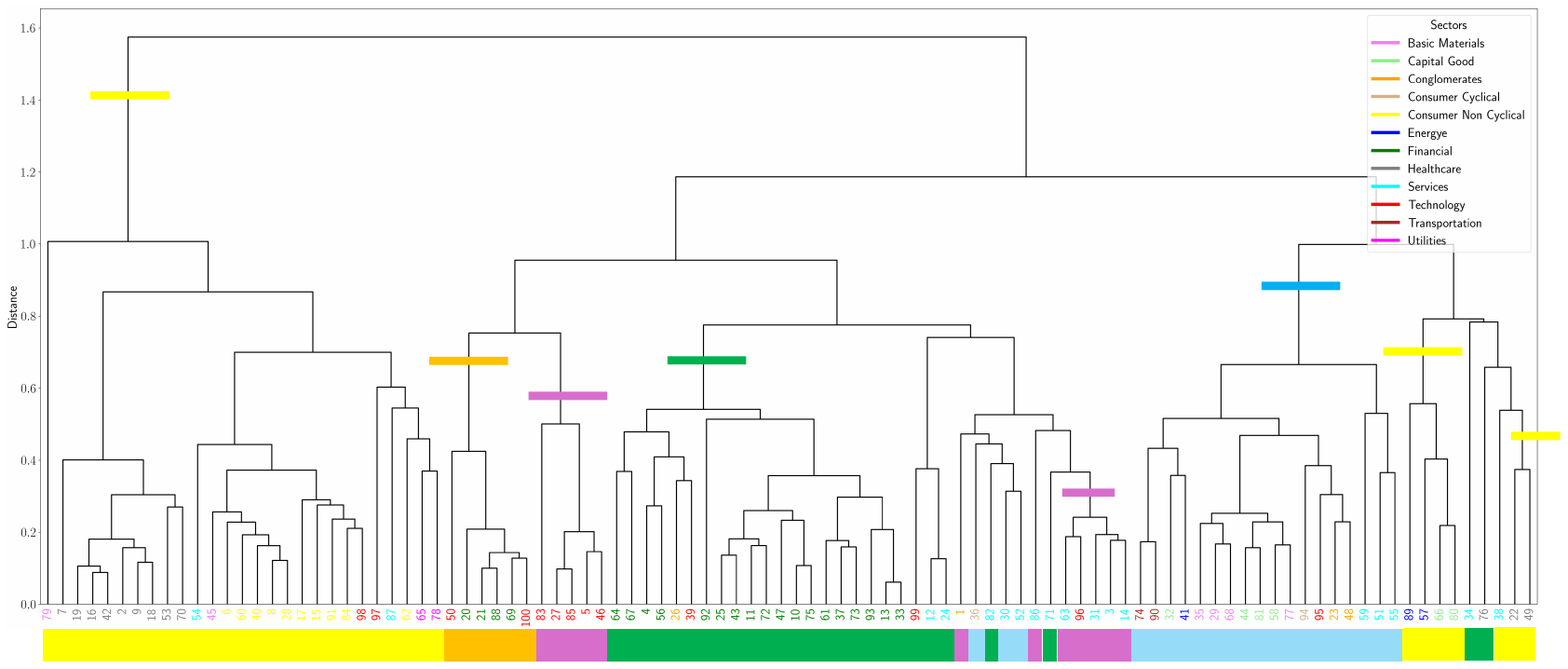} 
             \caption{(Color online) The left panel shows the community structure of the G network, see Fig. \ref{rend3GNNnet}, with the indication of the colours associated to each community. In the lower part of the right panel we show a color bar that show the color of the community each dendrogram leave belongs to. We also show the cuts of the dendrogram leaves that would correspond to the clusters induced by the communities shown in the left panel.}   \label{GNNHT} 
\end{center}
\end{figure}

In Fig. \ref{GNNHT} we compare the community structure of the G network, see Fig. \ref{rend3GNNnet}, with the cluster structure of the associated dendrogram, see Fig. \ref{rend3GNNmat}. In the left panel we show the colours associated to each community. In the lower part of the right panel we show a color bar that show the color of the community each dendrogram leave belongs to. We also show the cuts that one should perform in order to reproduce the communities of the left panel. Indeed. the superposition between clusters and communities is almost perfect.

In order to put this statement on more solid grounds we have ordered the elements in each community according to the order by which they appear in the dendrogram. Then we have assigned the same label to all elements of the community that occupy consecutive positions in the dendrogram, forming a group of at least three elements. We count eight such groups with sizes: 27, 4, 3, 23, 18, 5, 5, 6, for a total of 91 out of 100 elements. We can think of these groups as proxies of the dendrogram clusters. Indeed, a direct comparison shows that the association is perfect. We then associate a label to each single element that does not fall inside the groups. We thus realize a partition of the elements guided by the dendrogram clustering, see Table \ref{tab:GNNHT}. The Adjusgted Rand Index (ARI) \ref{ari} between such partitioning and the one given by the community detection algorithm is 0.77, which is quite high.
\begin{table} [H]
\scriptsize 
\begin{center}
\begin{tabular}{|| c | c | c | c || c  || c | c | c | c ||}
\hline
element &	community ID & order HT GNN ALCA& label & & element &	community ID & order HT GNN ALCA& label  \\ 
\hline
V79	& 1	& 1	& 1		& & V36	& 3	& 63	& 13 \\
V07	& 1	& 2	& 1		& & V30	& 3	& 65	& 14 \\
V19	& 1	& 3	& 1		& & V52	& 3	& 66	& 15 \\
V16	& 1	& 4	& 1		& & V74	& 3	& 74	& 5 \\
V42	& 1	& 5	& 1		& & V90	& 3	& 75	& 5 \\
V02	& 1	& 6	& 1		& & V32	& 3	& 76	& 5 \\
V09	& 1	& 7	& 1		& & V41	& 3	& 77	& 5 \\
V18	& 1	& 8	& 1		& & V35	& 3	& 78	& 5 \\
V53	& 1	& 9	& 1		& & V29	& 3	& 79	& 5 \\
V70	& 1	& 10	& 1		& & V68	& 3	& 80	& 5 \\
V54	& 1	& 11	& 1		& & V44	& 3	& 81	& 5 \\
V45	& 1	& 12	& 1		& & V81	& 3	& 82	& 5 \\
V06	& 1	& 13	& 1		& & V58	& 3	& 83	& 5 \\
V60	& 1	& 14	& 1		& & V77	& 3	& 84	& 5 \\
V40	& 1	& 15	& 1		& & V94	& 3	& 85	& 5 \\
V08	& 1	& 16	& 1		& & V95	& 3	& 86	& 5 \\
V28	& 1	& 17	& 1		& & V23	& 3	& 87	& 5 \\
V17	& 1	& 18	& 1		& & V48	& 3	& 88	& 5 \\
V15	& 1	& 19	& 1		& & V59	& 3	& 89	& 5 \\
V91	& 1	& 20	& 1		& & V51	& 3	& 90	& 5 \\
V84	& 1	& 21	& 1		& & V55	& 3	& 91	& 5 \\
V98	& 1	& 22	& 1		& & V83	& 4	& 34	& 6 \\
V97	& 1	& 23	& 1		& & V27	& 4	& 35	& 6 \\
V87	& 1	& 24	& 1		& & V85	& 4	& 36	& 6 \\
V62	& 1	& 25	& 1		& & V05	& 4	& 37	& 6 \\
V65	& 1	& 26	& 1		& & V46	& 4	& 38	& 6 \\
V78	& 1	& 27	& 1		& & V01	& 4	& 62	& 16 \\ 
V89	& 1	& 92	& 2		& & V86	& 4	& 67	& 17 \\
V57	& 1	& 93	& 2		& & V63	& 4	& 69	& 7 \\
V66	& 1	& 94	& 2		& & V96	& 4	& 70	& 7 \\
V80	& 1	& 95	& 2		& & V31	& 4	& 71	& 7 \\
V38	& 1	& 98	& 3		& & V03	& 4	& 72	& 7 \\
V22	& 1	& 99	& 3		& & V14	& 4	& 73	& 7 \\
V49	& 1	& 100& 3		& & V50	& 5	& 28	& 8 \\
V64	& 2	& 39	& 4		& & V20	& 5	& 29	& 8 \\
V67	& 2	& 40	& 4		& & V21	& 5	& 30	& 8 \\
V04	& 2	& 41	& 4		& & V88	& 5	& 31	& 8 \\
V56	& 2	& 42	& 4		& & V69	& 5	& 32	& 8 \\
V26	& 2	& 43	& 4		& & V100	& 5	& 33	& 8 \\
V39	& 2	& 44	& 4		& & 		&      &     	& \\
V92	& 2	& 45	& 4		& & 		&      &     	& \\ 			
V25	& 2	& 46	& 4		& & 		&      &     	& \\
V43	& 2	& 47	& 4		& & 		&      &     	& \\ 			
V11	& 2	& 48	& 4		& & 		&      &     	& \\ 			
V72	& 2	& 49	& 4		& & 		&      &     	& \\ 			
V47	& 2	& 50	& 4		& & 		&      &     	& \\ 			
V10	& 2	& 51	& 4		& & 		&      &     	& \\ 			
V75	& 2	& 52	& 4		& & 		&      &     	& \\ 			
V61	& 2	& 53	& 4		& & 		&      &     	& \\ 			
V37	& 2	& 54	& 4		& & 		&      &     	& \\ 			
V73	& 2	& 55	& 4		& & 		&      &     	& \\ 			
V93	& 2	& 56	& 4		& & 		&      &     	& \\ 			
V13	& 2	& 57	& 4		& & 		&      &     	& \\ 			
V33	& 2	& 58	& 4		& & 		&      &     	& \\ 			
V99	& 2	& 59	& 4		& & 		&      &     	& \\ 			
V12	& 2	& 60	& 4		& & 		&      &     	& \\ 			
V24	& 2	& 61	& 4		& & 		&      &     	& \\ 			
V82	& 2	& 64	& 9		& & 		&      &     	& \\ 			
V71	& 2	& 68	& 10		& & 		&      &     	& \\ 			
V34	& 2	& 96	& 11		& & 		&      &     	& \\ 			
V76	& 2	& 97	& 12		& & 		&      &     	& \\ 			
\hline
\end{tabular}
\end{center}
\caption{The first colums shows the element. The membership of each element to one of the communities of the G network is shown in the second column. The third column shows the order by which the elements enter the dendrogram. In the fourth column we show the label that have been assigned to the groups formed by at least three elements that occupy consecutive positions in the dendrogram. We thus realize a partition of the elements guided by the dendrogram clustering.} \label{tab:GNNHT}
\end{table}

Such result suggests that the community structure detected in the network that is constructed by aggregating the information on the first $k$ nearest neighbouring nodes is somehow related to the clustering structure of the dendrogram. Of course, this is not a proof. We will give more quantitative evidence of that in the next section. it is worth mentioning that the above procedure can be iterated inside each community, see Fig. \ref{GNNHT}, of the G network. This would allow to better capture the hierarchical nature of the dendrogram, as illustrated in Appendix \ref{EMPressubcomm}.

As a final comment, we want to emphasize that we have also tried to partition the network G with the Radatool \cite{DA} and the Louvain \cite{louvain} community detection algorithms: the obtained results are qualitatively equivalent to the ones presented here. In particular, the ARI obtained with these two methodologies are equal to ARI=0.53 and ARI=0.74, respectively.

\subsection{Surrogate data} \label{EMPsurr}

\begin{figure}[H]
	\begin{center} 
		\includegraphics[scale = 1.35]{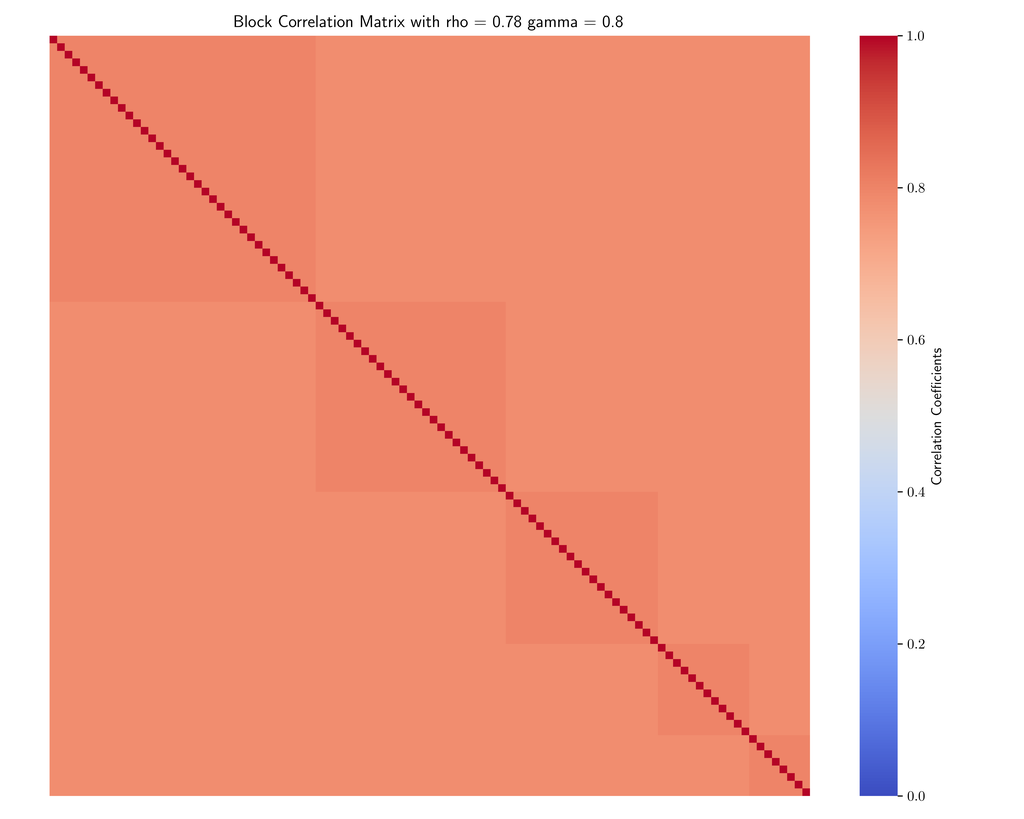} 
		\includegraphics[scale = 0.35]{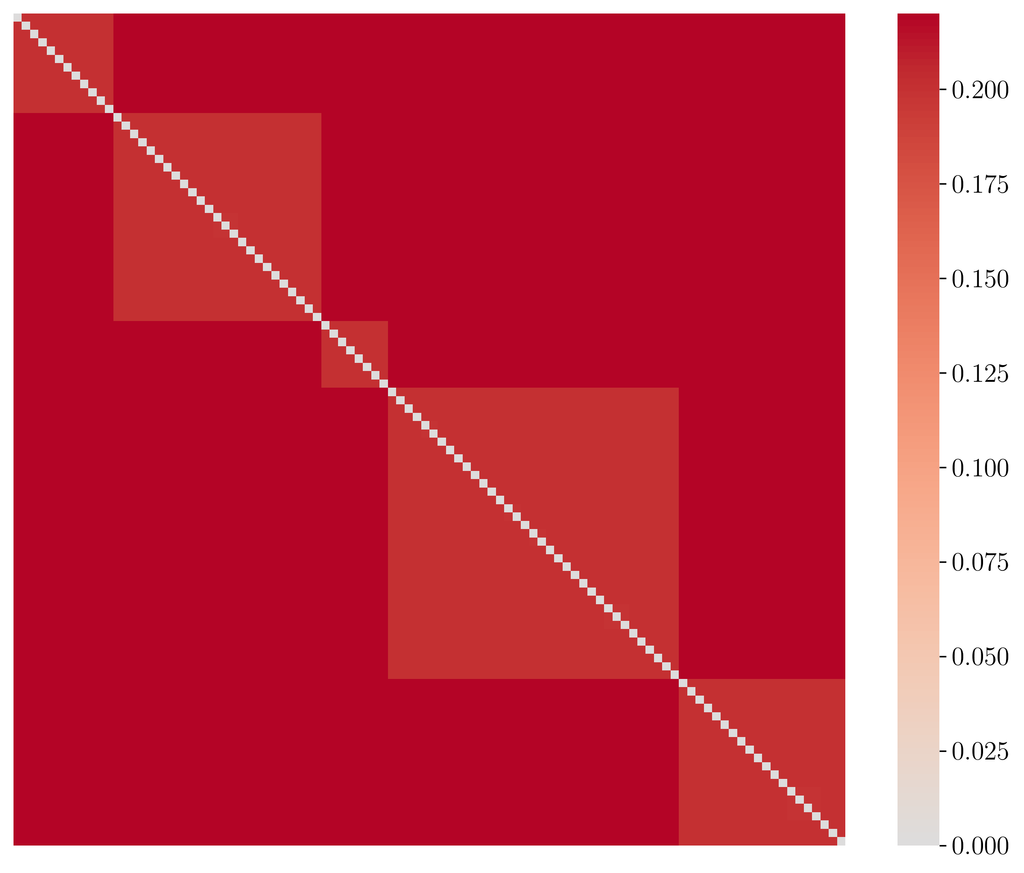} 
		\includegraphics[scale = 0.70]{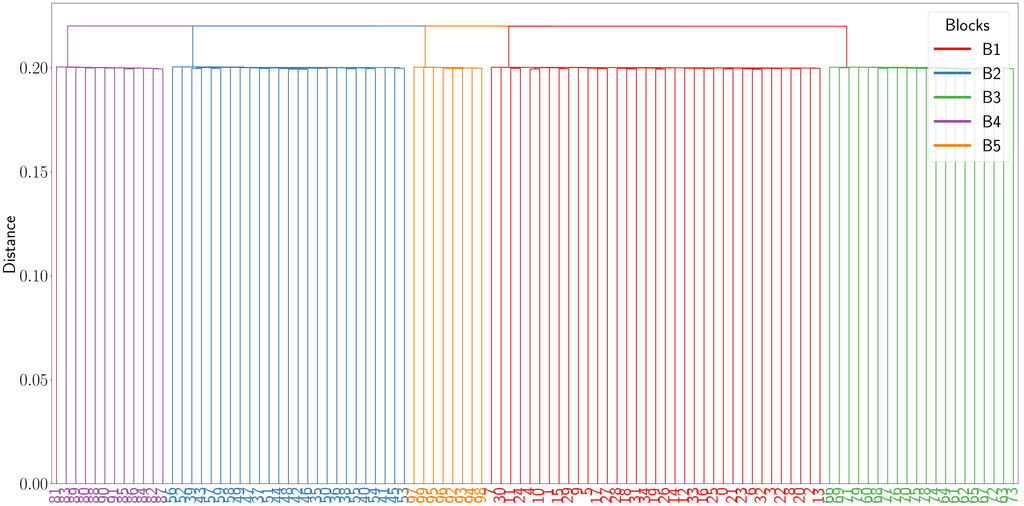} 
		\caption{(Color online) Clustering results for the surrogate timeseries generated with $T = 10^6$, $\gamma^2 = 0.8$, and $\rho = 0.78$, using average-linkage hierarchical clustering based on the Pearson correlation distance. The first panel shows the correlation matrix $C$ used to generate the data, the second panel shows the ultrametric matrix $D_{P}$ reordered according to the dendrogram, and the third panel shows the resulting dendrogram, with branches and leaf labels colored according to block membership.}   \label{surrogate} 
	\end{center}
\end{figure}

Let us now consider the methodology of section \ref{surrdata}. We generate N=100 timeseries whose correlation structure is given by the matrix $C$ shown in the left panel of Fig. \ref{surrogate}. We considered a number of clusters given by $B=5$ and $\gamma^2 =0.8$, $\rho=0.78$ in order to simulate a situation in which nodes in the same community are strongly correlated and different communities are also closely linked with each other. The wanted communities have size: 35, 25, 20, 12, 8. In the central panel of  the figure we show dendrogram obtained by applying average linkage clustering algorithm to the correlation matrix obtained by using the Pearson correlation coefficient when the length of the times series is $T=10^6$. One would expect that all stocks in the same community would be attached to the same clade and, moreover, the five clades relative to the five clusters are all at the same height. The dendrogram shows essentially what is expected, deviation being due to the fact that we are simulating timeseries with a finite, although large, length.

\begin{figure}[H]
	\begin{center}
		{{\includegraphics[scale = 0.35]{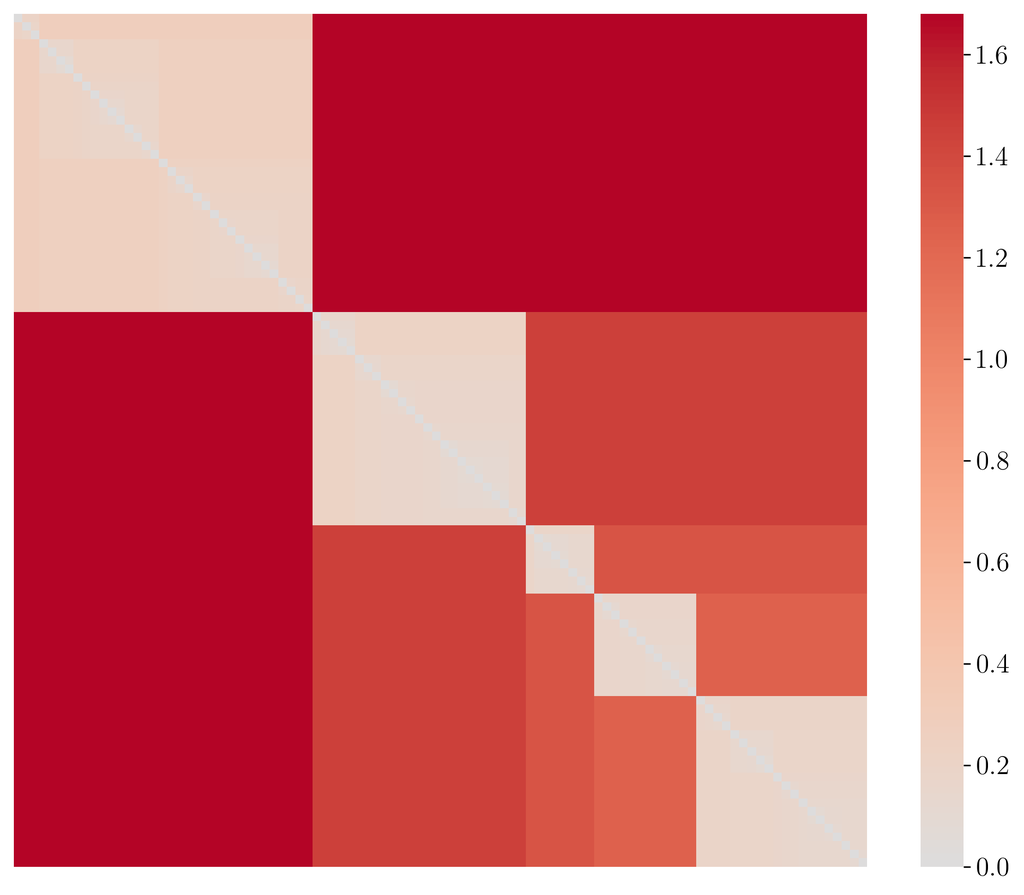},\includegraphics[scale = 0.55]{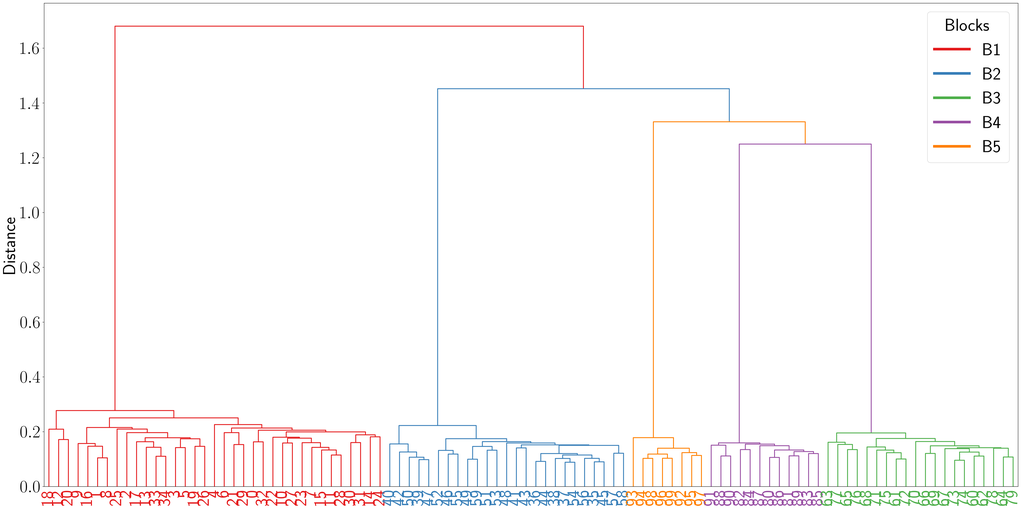}}
		 {\includegraphics[scale = 0.35]{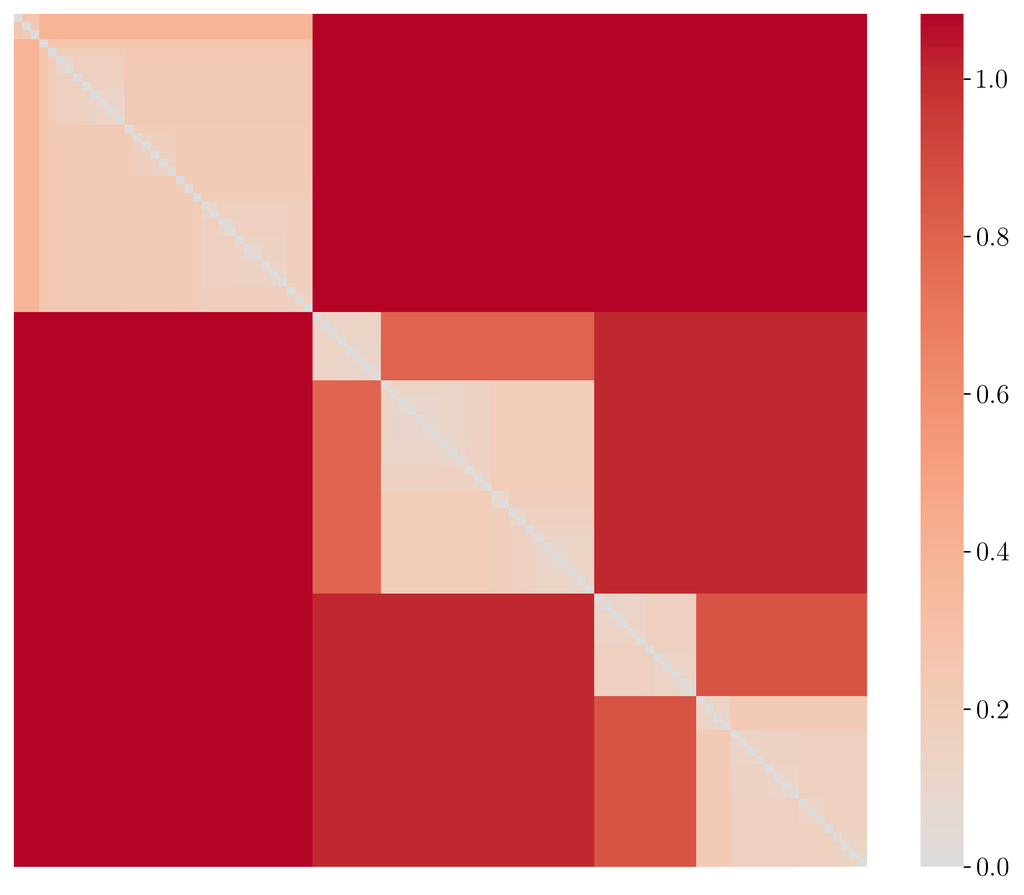},\includegraphics[scale = 0.55]{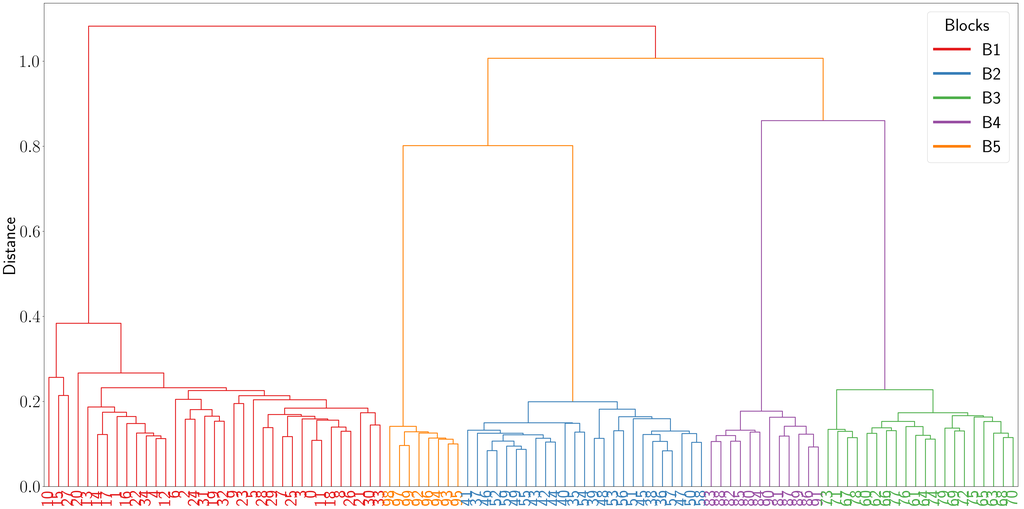}}}\\
		{{\includegraphics[scale = 0.35]{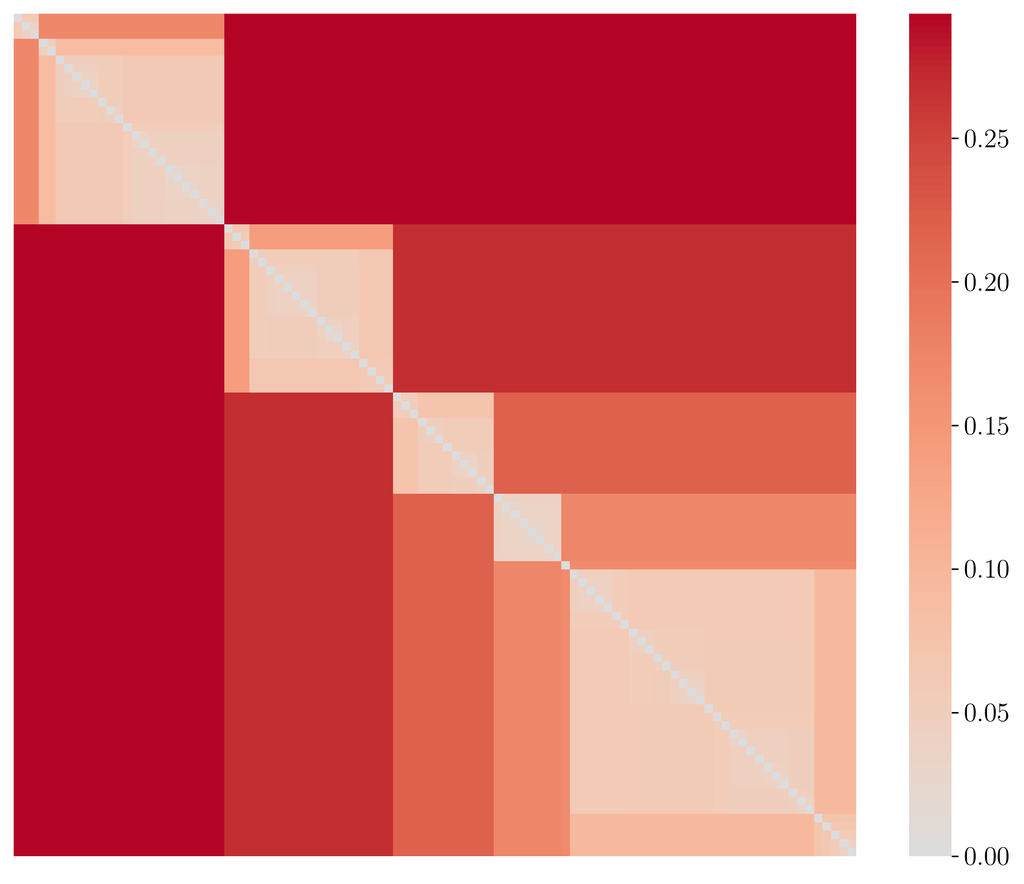},\includegraphics[scale = 0.55]{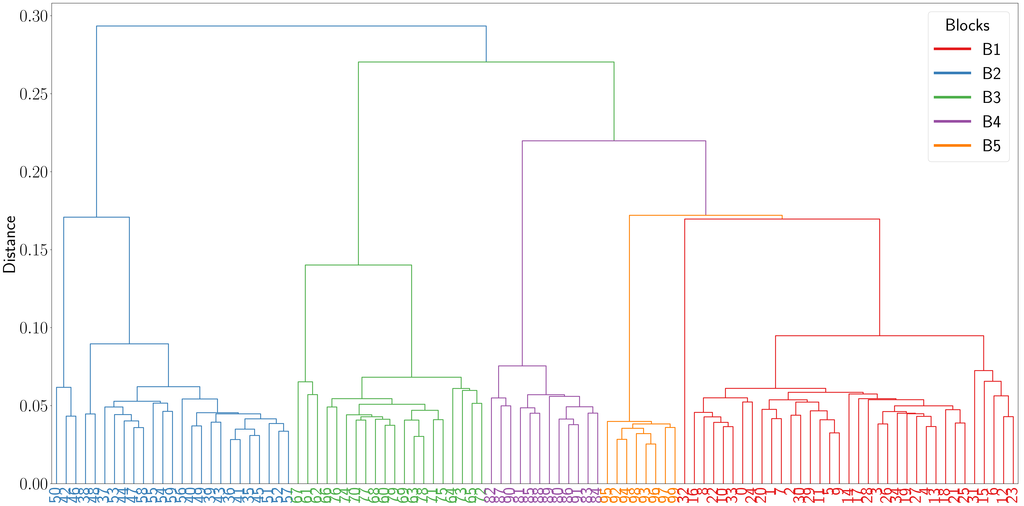}}
		 {\includegraphics[scale = 0.35]{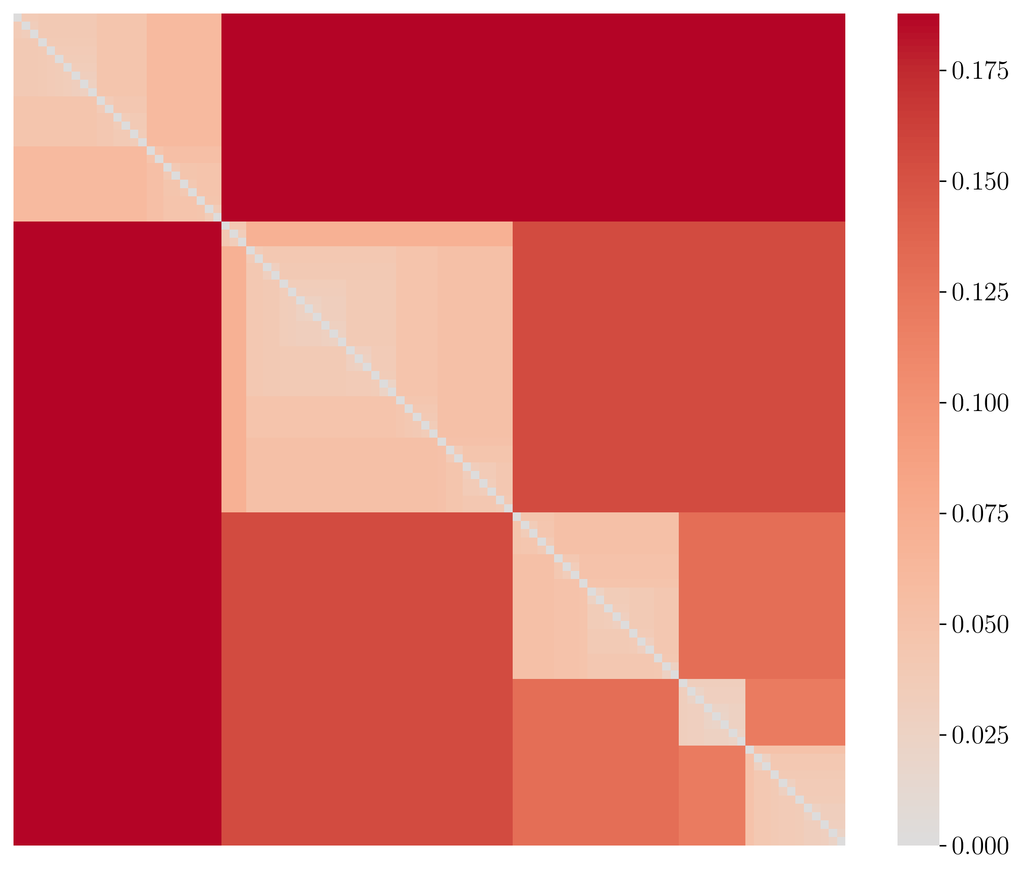},\includegraphics[scale = 0.55]{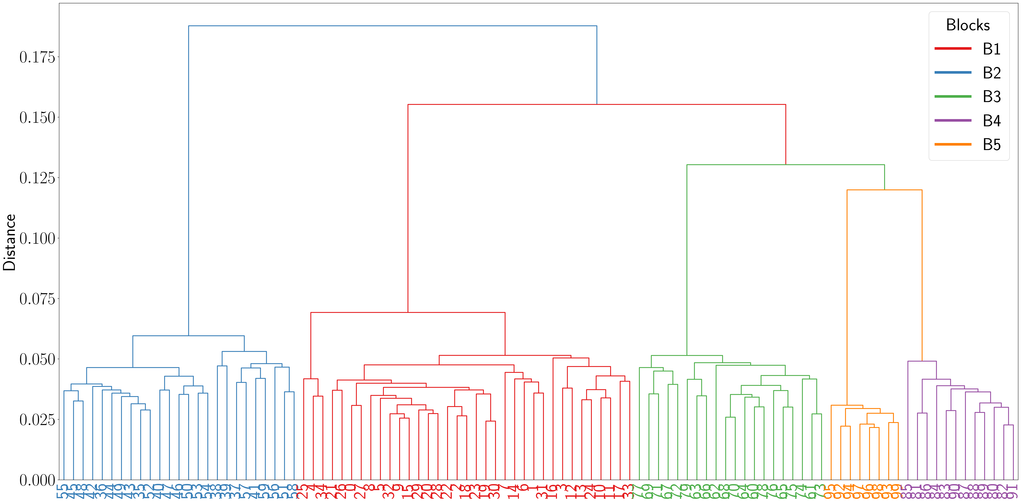}}}\\
		\caption{(Color online) Clustering results for surrogate timeseries generated with $\gamma^2 = 0.8$, $\rho=0.78$ and different values of $T$, obtained using the GNN ALCA with k=5 employing the Euclidean distance.. For each value of $T$, the ordered ultrametric matrix $D_{GNN}$ and the corresponding dendrogram are shown, with branches and leaf labels colored according to the block membership of each timeseries. The upper panels report the results for $T = 10^4$ (top-left) and $T = 10^5$ (top-right), while the lower panels show those for $T = 10^6$ (bottom-left) and $T = 10^7$ (bottom-right).} \label{GNNdendroT} 
	\end{center}
\end{figure}

Let us now consider the GNN ALCA approach. In Fig. \ref{GNNdendroT} we show four dendrograms obtained by considering the GNN formalism  (right) and the associated subdominant ultrametric distances (left) with $k=5$ and different values of $T$. As already observed in the previous section, the fact that the clades are so differentiated might depend by the fact that GNN, based on nonlinear transformations, probably amplificates  small differences among correlations event if they are small. Naturally as long as $T$ increases these differences are less evident.

To put this last statement on a more quantitative basis, in Table \ref{tab:heightsclades}, for different values of $T$, we show the minimum and the maximum values of the clades at which elements of the same community attach to each other. As mentioned above, given the structure of the model, see Eq. \ref{surro}, one would expect that these number coincide. indeed one can see that as long as $T$ increases, the difference gets smaller. 
\begin{table} [H]
           \begin{center}
           \begin{tabular}{|| c | c | c | c | c || c | c | c | c | c ||}
           \hline
		\textbf{T} & \textbf{Community ID} & \textbf{D\_min} & \textbf{D\_max}  & spread & \textbf{T} & \textbf{Community ID} & \textbf{D\_min} & \textbf{D\_max} & spread  \\ \hline
		$10^4$    &1                                   & 0.089                & 0.297                 & 0.208 & $10^5$   &1                                   & 0.120                & 0.356                   & 0.235 \\	
		                & 2                                  & 0.096                & 0.209                 & 0.113 &                & 2                                  & 0.112                & 0.278                   & 0.166 \\	
		                & 3                                  & 0.108                & 0.226                 & 0.117 &                & 3                                  & 0.091                & 0.259                   & 0.168 \\
		                & 4                                  & 0.127                & 0.208                 & 0.081 &                & 4                                  & 0.094                & 0.176                   & 0.082 \\
		                & 5                                  & 0.124                & 0.189                 & 0.065 &                & 5                                  & 0.100                & 0.176                   & 0.076 \\ \hline
		\hline                
		$10^5$    &1                                   & 0.033                & 0.196                 & 0.163 & $10^7$  &1                                   & 0.029                & 0.074                     & 0.045 \\	
		                & 2                                  & 0.033                & 0.176                 & 0.142 &               & 2                                  & 0.028                & 0.068                     & 0.040 \\	
		                & 3                                  & 0.028                & 0.171                 & 0.143 &               & 3                                  & 0.034                & 0.067                     & 0.033 \\
		                & 4                                  & 0.031                & 0.064                 & 0.033 &               & 4                                  & 0.024                & 0.048                     & 0.024 \\
		                & 5                                  & 0.034                & 0.049                 & 0.015 &               & 5                                  & 0.043                & 0.057                     & 0.014 \\ \hline
	\end{tabular}
	\end{center}
	\caption{Minimum and maximum values of the clades inside each community for the dendrograms of Fig. \ref{GNNdendroT} obtained with the surrogate timeseries generated with $\gamma^2 = 0.8$, $\rho=0.78$ and different values of $T$. The upper portions of the table report the results for $T = 10^4$ (top-left) and $T = 10^5$ (top-right), while the lower parts show those for $T = 10^6$ (bottom-left) and $T = 10^7$ (bottom-right).}  \label{tab:heightsclades}
\end{table}

Having clarified what is the role of the fact that we are considering timeseries with a finite, although large, length, we can now come back to our original aim. As mentioned at the end of the previous section, we want to use the model of Eq. \ref{surro} to show that the community structure detected in the network G that is constructed by aggregating the information on the first K nearest neighbouring nodes is somehow related to the clustering structure of the dendrogram. 

In fact, in Table \ref{tab:similaritysurr} we show the similarity, see Eq. \ref{frob}, between the subdominant ultrametric matrix $D_{P}$ associated to the dendrogram of Fig. \ref{surrogate} and the subdominant ultrametric matrix $D_{GNN}$ associated to the dendrogram of Fig. \ref{GNNdendroT} with $T=10^6$. The similarity is about 0.940. Such value should be compared (i) with the similarity between $D_p$ and $C$, i.e., $1.000$ and (ii) with the similarity between $D_{GNN}$ and $C$, i.e., $0.916$. Taken all together, such similarity values tell us that with a sufficiently large $T$ we well reconstruct the wanted correlation structure and, moreover, the dendrograms of Fig. \ref{surrogate} and  Fig. \ref{GNNdendroT}, although seemingly different to the eye, are indeed carrying the same information. This is the same situation we had for the empirical data considered in the previous section. The table shows the similarity values considered above for different values of $T$. As long as $T$ increases, we observe that the similarity between  $D_{GNN}$ and $D_P$ increases as well, thus indicating that the GNN dendrograms get closer and closer to the one obtained by using the Pearson similarity. This enables us in studying the cluster structure of the dendrograms obtained with the GNN ALCA approach as a proxy of the cluster structure of the dendrograms obtained with more classical multivariate techniques as the one shown in Fig. \ref{surrogate}.
\begin{table}[H]
	\centering
	\begin{tabular}{lccc l l lccc}
		\toprule
		$T=10^4$             & \textbf{C} & \textbf{Pearson} & \textbf{GNN} & $\, \, \, \, $ & $\, \, \, \, $ &$T=10^5$     & \textbf{C} & \textbf{Pearson} & \textbf{GNN} \\
		\midrule
		\textbf{C}              & 1.000       & 1.000                  & 0.915            & \quad & \quad & \textbf{C}             & 1.000      & 1.000                   & 0.933\\
		\textbf{Pearson}   & 1.000       & 1.000                  & 0.915            & \quad &\quad & \textbf{Pearson}   & 1.000      & 1.000                   & 0.933 \\
		\textbf{GNN}        & 0.915        & 0.915                  & 1.000           & \quad & \quad & \textbf{GNN}        & 0.933      & 0.933                   & 1.000 \\
		\bottomrule
		\toprule 
		\\
		 $T=10^6$             & \textbf{C} & \textbf{Pearson} & \textbf{GNN} & $\, \, \, \, $ & $\, \, \, \, $ &$T=10^7$     & \textbf{C} & \textbf{Pearson} & \textbf{GNN} \\
		\midrule
		\textbf{C}              & 1.000       & 1.000                  & 0.940            & \quad & \quad & \textbf{C}             & 1.000      & 1.000                   & 0.944\\
		\textbf{Pearson}   & 1.000       & 1.000                  & 0.940             & \quad & \quad & \textbf{Pearson}  & 1.000      & 1.000                   & 0.944 \\
		\textbf{GNN}        & 0.940        & 0.940                  & 1.000            & \quad & \quad & \textbf{GNN}        & 0.944     & 0.944                   & 1.000 \\
		\bottomrule
	\end{tabular}
	\caption{Frobenius similarity matrix between the matrix $1-C$, the ultrametric distance matrix $D_{P}$ and the ultrametric distance matrix $D_{GNN}$. All matrices have been reordered according the the GNN dendrogram of Fig. \ref{GNNdendroT}. The upper portions of the table report the results for $T = 10^4$ (top-left) and $T = 10^5$ (top-right), while the lower parts show those for $T = 10^6$ (bottom-left) and $T = 10^7$ (bottom-right).}
	\label{tab:similaritysurr}
\end{table}

\begin{figure}[H]
\begin{center} 
             {\includegraphics[scale = 0.18]{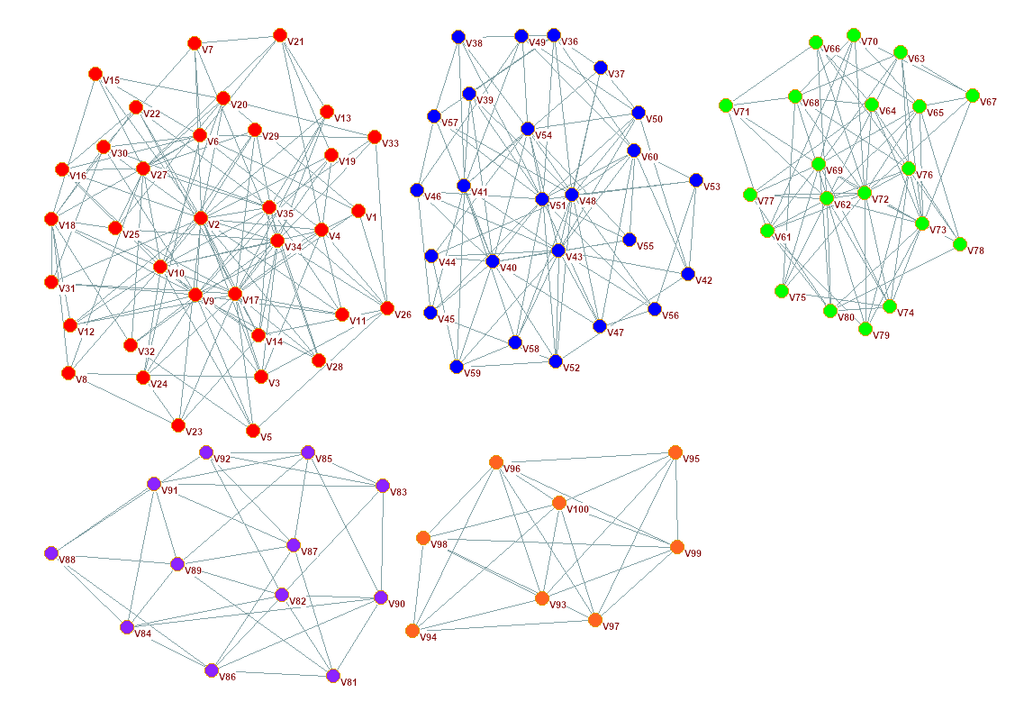} 
              \includegraphics[scale = 0.18]{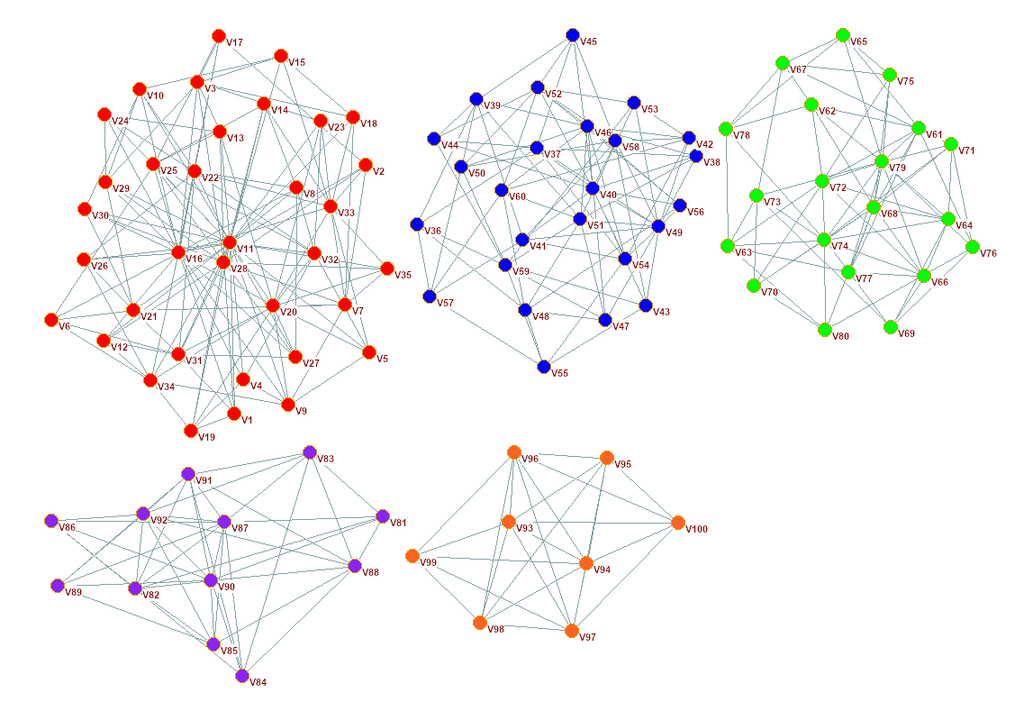} }\\
             {\includegraphics[scale = 0.18]{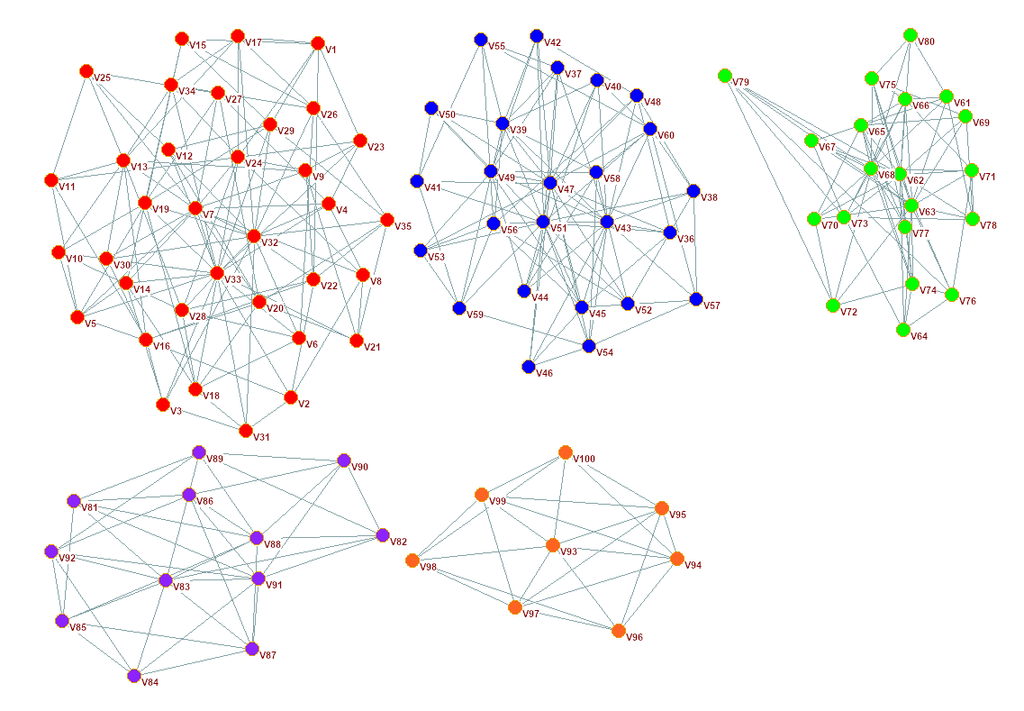} 
              \includegraphics[scale = 0.18]{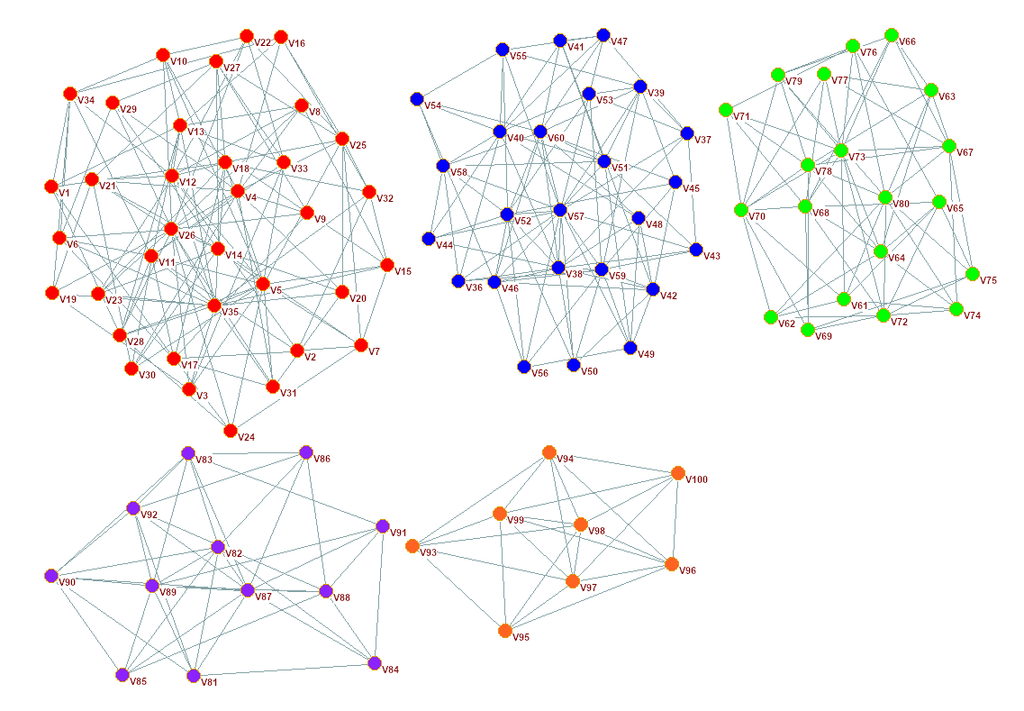}} 
             \caption{(Color online) Partition into communities of the KNN graph ($k=5$) for the surrogate timeseries built with $\gamma^2=0.8$, $\rho=0.78$ and varying $T$. In the upper panel, we have the communities for $T=10^4$ and $T=10^5$, in the lower ones we show the partitioning for $T=10^6$ and $T=10^7$.}   \label{surr3GNNnet} 
\end{center}
\end{figure}

As mentioned in the introduction, one main objectives of the present work is that of showing that, starting from a certain set of N timeseries, we want to use GNN as a guide for the identification of the clusters within a hierarchical tree or dendrogram obtained from such N timeseries. We start noticing that the correlation structure imposed by the $C$ matrix, naturally induces a community structure in the network that is constructed by aggregating the information on the first $k=5$ nearest neighbouring nodes. Such network is shown in Fig \ref{surr3GNNnet} for different values of $T$. One can observe that the network is naturally partitioned into five connected components, with size 35, 25, 20, 12, 8, i.e. the same structure of the matrix $C$.

\begin{figure}[H]
	\begin{center}
	\begin{tabular}{cc}
		\includegraphics[width=0.18\textwidth]{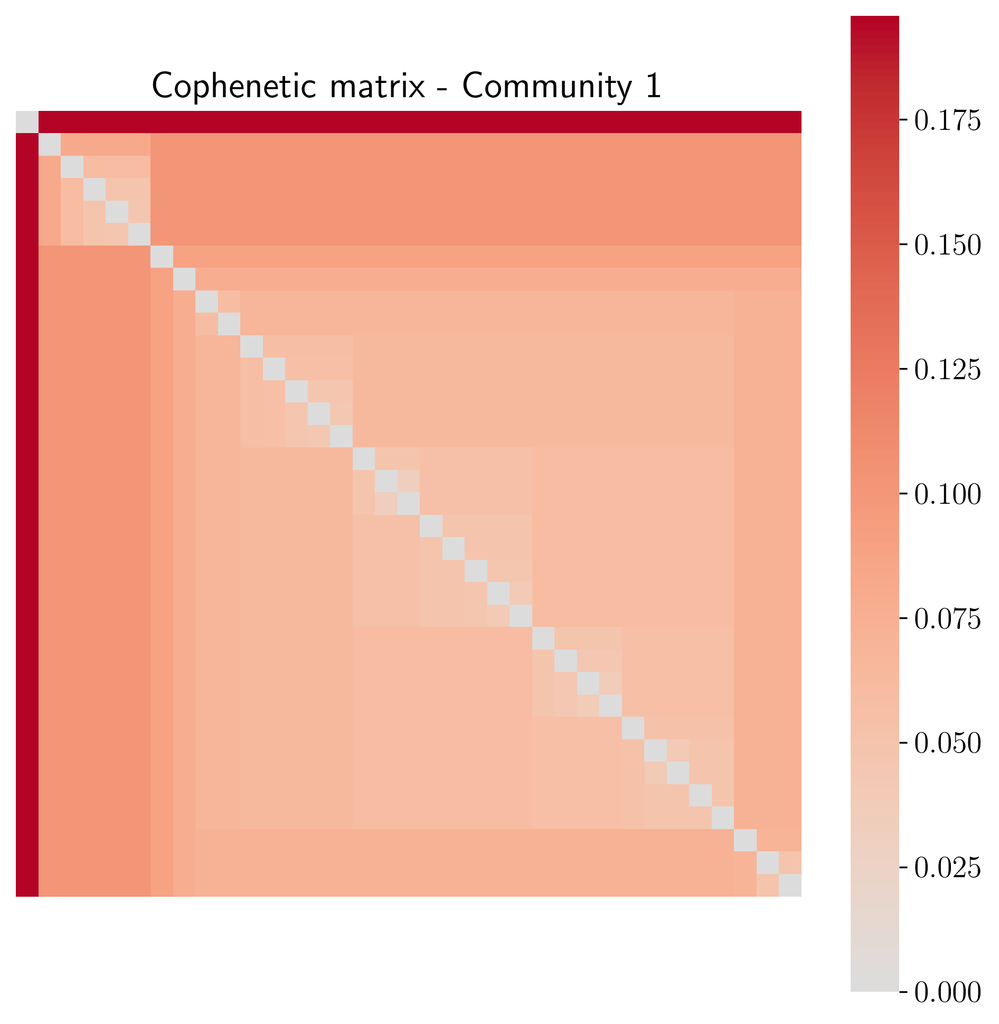} & \includegraphics[width=0.42\textwidth]{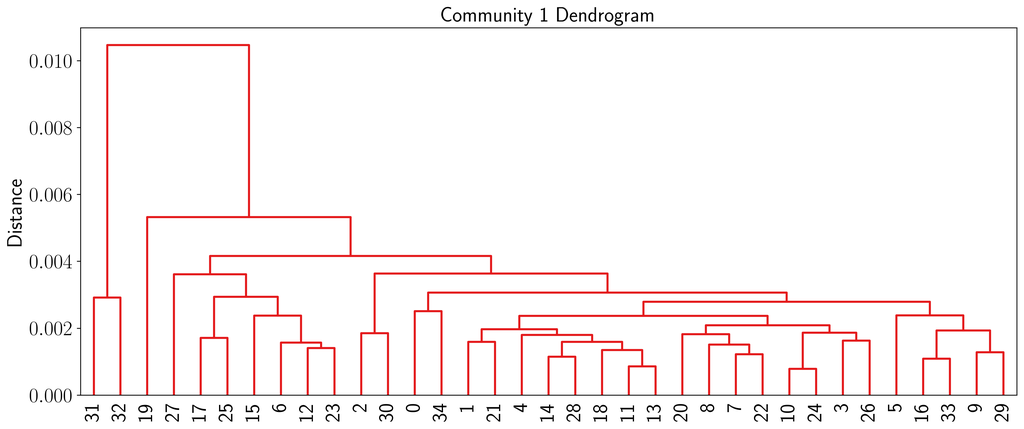} \\	
		\includegraphics[width=0.18\textwidth]{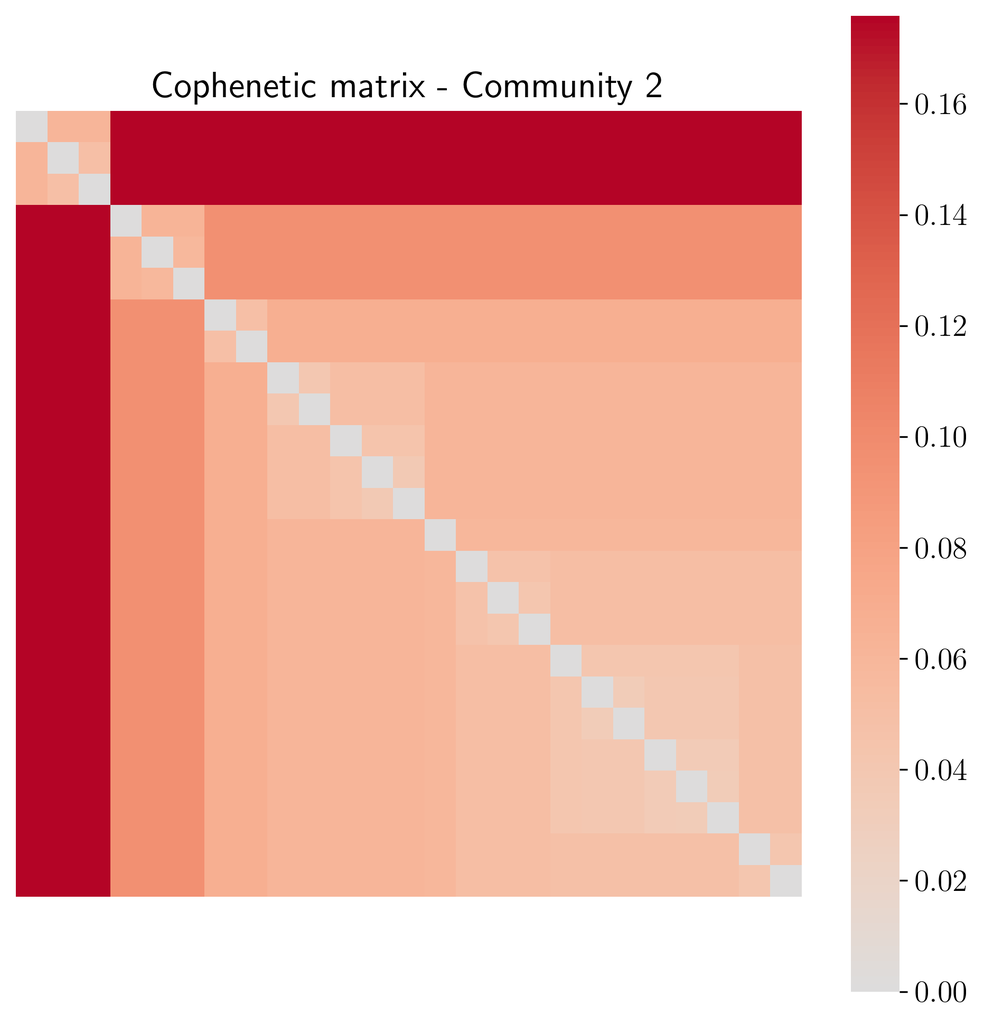} & \includegraphics[width=0.42\textwidth]{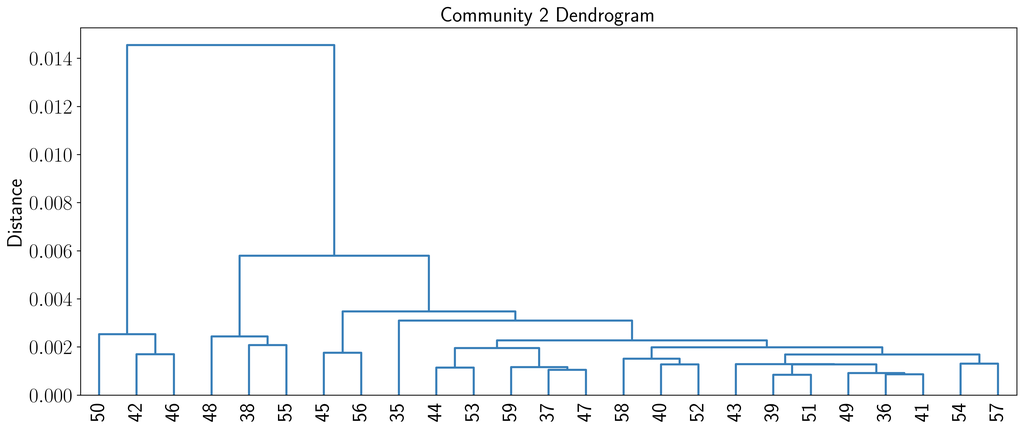} \\
		\includegraphics[width=0.18\textwidth]{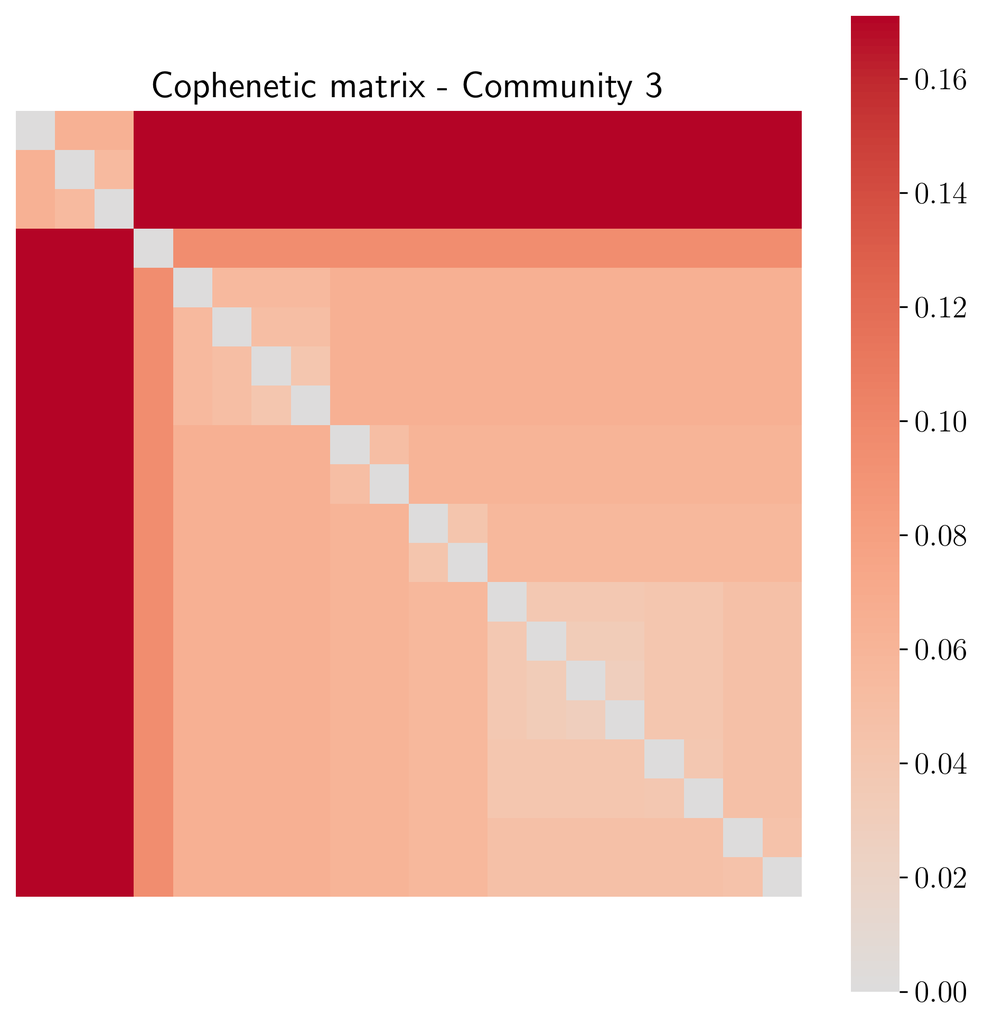} & \includegraphics[width=0.42\textwidth]{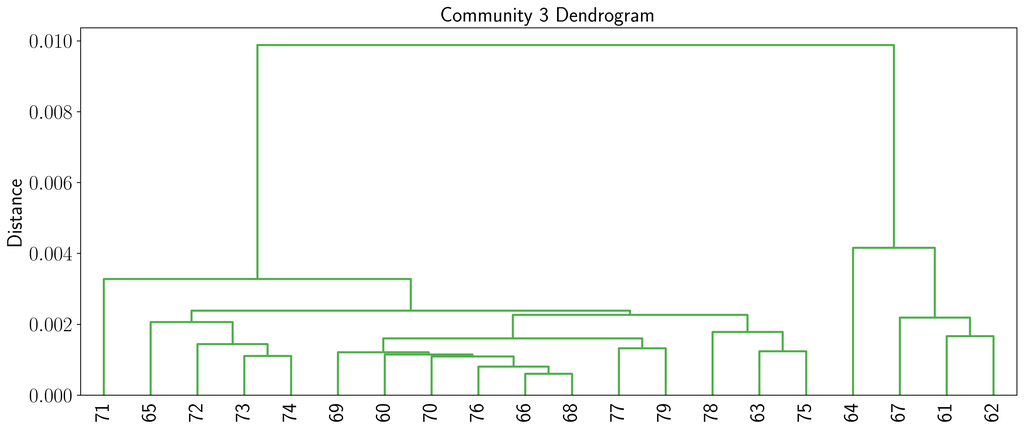} \\
		\includegraphics[width=0.18\textwidth]{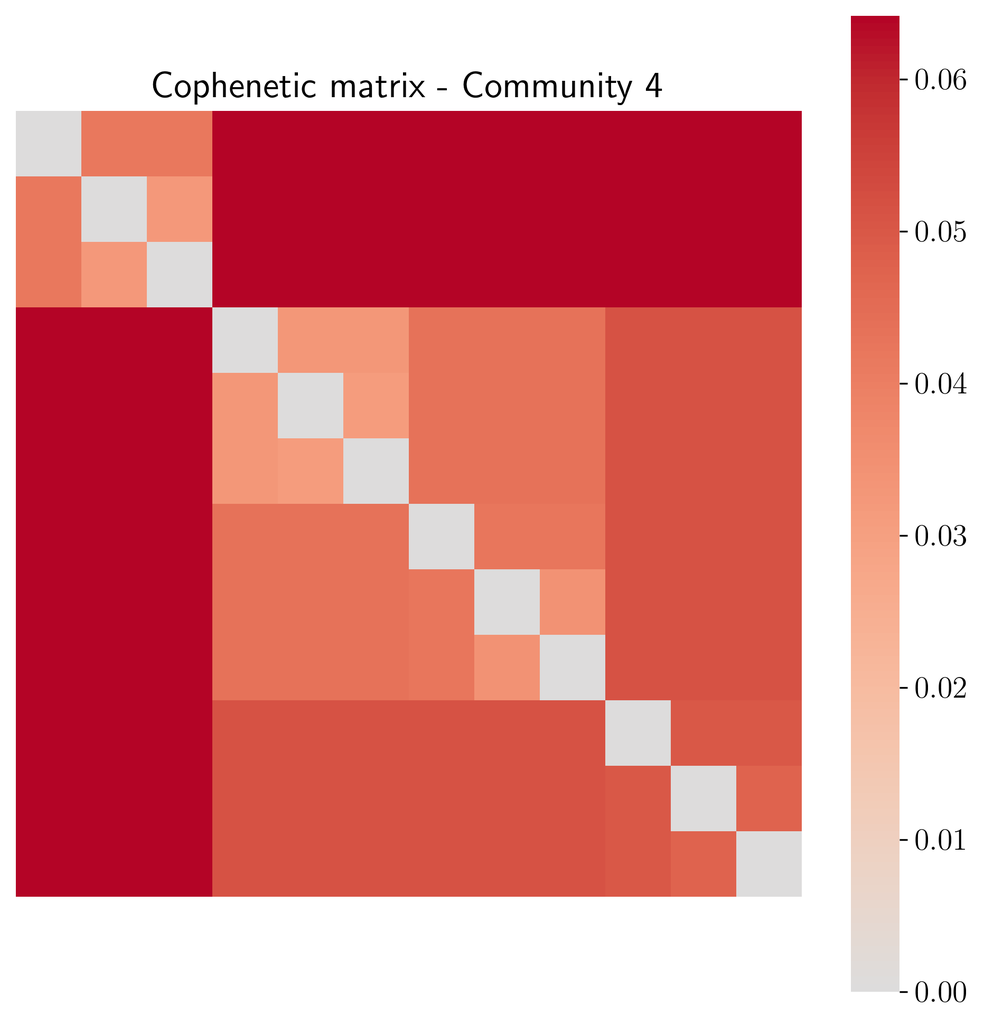} & \includegraphics[width=0.42\textwidth]{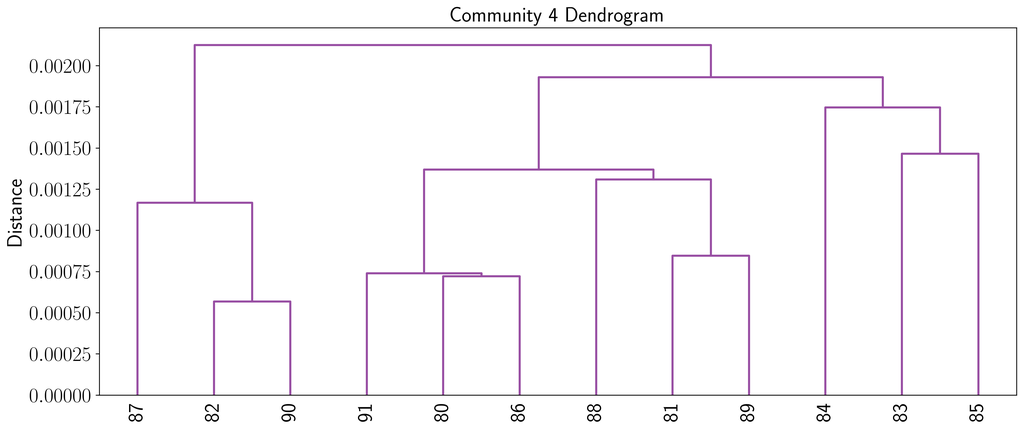} \\
		\includegraphics[width=0.18\textwidth]{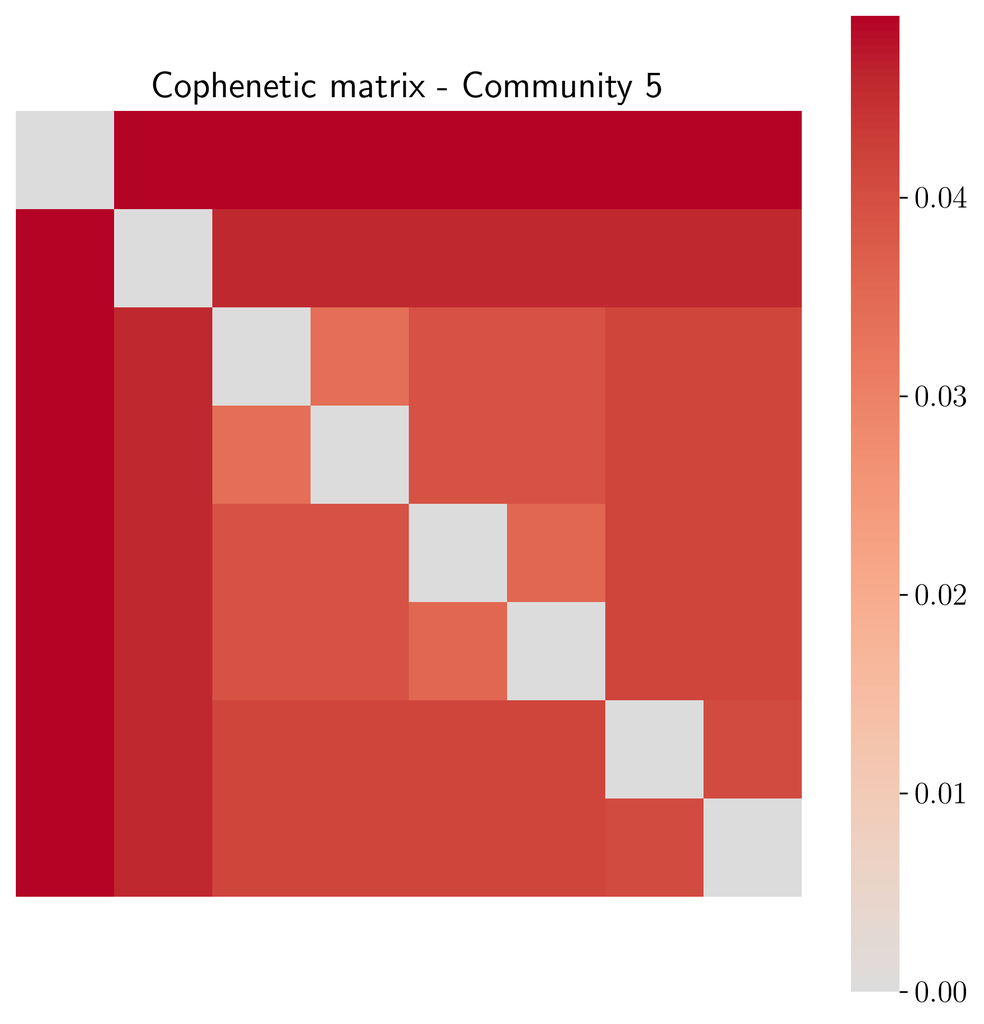} & \includegraphics[width=0.42\textwidth]{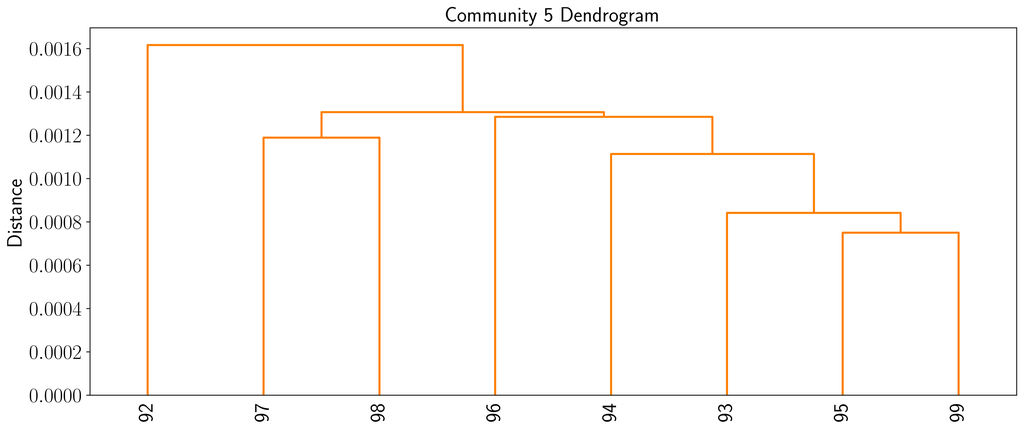} \\
	\end{tabular}
	\end{center}
	\caption{Cophenetic matrices (left column) and corresponding dendrograms (right column) for the five communities identified. Rows correspond to Communities 1--5. Data are relative to the GNN ALCA with k=5 employing the Euclidean distance starting from the surrogate timeseries generated with $\gamma^2 = 0.8$, $\rho=0.78$ and $T=10^6$.} \label{fig:gnn_communitiesD}	
\end{figure}

The central result of the present work is that these five connected components are traceable in the dendrogram of Fig. \ref{GNNdendroT}, despite the distortion introduced by the finite size of the timeseries. In such dendrogram we can isolate the five portions shown in the right panels of Fig. \ref{fig:gnn_communitiesD}. The panels on the right show the corresponding subdominant ultrametric matrices $D_{GNN}^{(i)}$, $i=1, \cdots, 5$. Once again we want to emphasize that the internal structure observable in these dendrograms and matrices is an artifact due to the finite size of the surrogate timeseries.

In Table \ref{tab:similaritysurr} we have already seen that the similarity between $C$ and the subdominant ultrametric matrix $D_{GNN}$ associated to the dendrogram of Fig. \ref{GNNdendroT} with $T=10^6$ is equal to $0.934$. We can compute the same similarity for each of the 5 connected components separately. The results are shown in Table \ref{tab:similaritysurr5} for all the different values of $T$ considered in this work. The last column of the table reports the similarity already shown in Table \ref{tab:similaritysurr}. For each value of $T$, the entries relative to the communities represent the similarity between the analog of the matrices shown in the left panels of Fig. \ref{fig:gnn_communitiesD} for $T=10^6$ and the corresponding portion of the $C$ matrix, i.e. the factor $\gamma^2$ of Eq. \ref{surro}. Overall, the similarity values computed community-by-community are higher than those computed for the entire matrix.  This probably reflects the fact that the higher clades of each community attach to each other at levels that are different from each other due to finite size effects amplified by the GNN intrinsic nonlinearities. In principle, for timeseries of infinite length, as shown in the dendrogram of Fig. \ref{surrogate}, they should all link at a level compatible to the $\rho$ factor of Eq. \ref{surro}.
\begin{table}[H]
	\begin{center}
	\begin{tabular}{|| c | c | c | c | c | c | c | c ||}
	        \hline
		$T$      & comm 1 (35) & comm 2 (25) & comm 3 (20) & comm 4 (12) & comm 5  (8) & net (100)\\ \hline
		$10^4$      & 0.994     & 0.990     & 0.985     & 0.992     & 0.986     & 0.914     \\ \hline
		$10^5$      & 0.962     & 0.991     & 0.966     & 0.991     & 0.995     & 0.933     \\ \hline
		$10^6$      & 0.951     & 0.963     & 0.931     & 0.989     & 0.992     & 0.940     \\ \hline
		$10^7$      & 0.979     & 0.980     & 0.992     & 0.991     & 0.996     & 0.944     \\ \hline
	\end{tabular}
	\end{center}
	\caption{Frobenius similarity between the blocks of the matrix $1-C$ corresponding to the five considered communities and the ultrametric distance matrices $D_{GNN}^{(i)}$, $i=1, \cdots, 5$. Both matrices have been reordered according the the GNN fdendrogram of Fig. \ref{GNNdendroT}. In each row we show data for the different values of $T$. Data are relative to the GNN-based approach with average linkage hierarchical clustering and the Euclidean distance starting from the surrogate timeseries generated with $\gamma^2 = 0.8$, $\rho=0.78$.} \label{tab:similaritysurr5}
\end{table}

In fact, when we consider the same model with $\rho=0.2$, we observe a different behaviour, as shown in Table \ref{tab:similaritysurr5lowerrho}. The case $\rho=0.2$ mimics a situation in which the five communities of the models are very loosely correlated with each other. Therefore, the role of the higher clades of the dendrogram become less relevant and this is shown in the table, where for values of $T$ sufficiently high, the difference between the similarity values computed inside each community and those computed over the whole network are increasingly similar.
\begin{table}[H]
	\begin{center}
	\begin{tabular}{|| c | c | c | c | c | c | c | c ||}
	        \hline
		$T$      & comm 1 (35) & comm 2 (25) & comm 3 (20) & comm 4 (12) & comm 5  (8) & net (100)\\ \hline
		$10^4$ & 0.838    & 0.878    & 0.849    & 0.901    & 0.915    & 0.991     \\ \hline
		$10^5$ & 0.893    & 0.915    & 0.933    & 0.973    & 0.978    & 0.988     \\ \hline
		$10^6$ & 0.990    & 0.965    & 0.964    & 0.978    & 0.993    & 0.989     \\ \hline
		$10^7$ & 0.994    & 0.989    & 0.989    & 0.992    & 0.992    & 0.987     \\ \hline
	\end{tabular}
	\end{center}
	\caption{Frobenius similarity between the blocks of the matrix $1-C$ corresponding to the five considered communities and the ultrametric distance matrices $D_{GNN}^{(i)}$, $i=1, \cdots, 5$. Both matrices have been reordered according the the GNN fdendrogram of Fig. \ref{GNNdendroT}. In each row we show data for the different values of $T$. Data are relative to the GNN-based approach with average linkage hierarchical clustering and the Euclidean distance starting from the surrogate timeseries generated with $\gamma^2 = 0.8$, $\rho=0.20$.} \label{tab:similaritysurr5lowerrho}
\end{table}

Two final comments are in order. First we want to emphasize that the results shown above can be read in terms of XAI: in fact, the cluster structure of the dendrograms obtained with the GNN methodology are explained in terms of the community structures of the network G. That was the second important aim of this work, as mentioned in the introduction.

Secondly we want to recall that the results reported above are all relative to one single realization of the timeseries generated by using the model of Eq. \ref{surro}. This has been done on purpose, in order to emphasize that the possibility of cutting a dendrogram being guided by the community structure of the networks of Fig. \ref{surr3GNNnet} is valid for each realization rather than {\em{on average}}. We can however confirm that when repeating the investigations over many model's realizations the numerical values reported in Table \ref{tab:similaritysurr} and \ref{tab:similaritysurr5} are maintained at the second decimal digit.

\section{Conclusions} \label{concl}

We have shown how the community structure of the K-NN graph G, which serves as a structural prior for the GNN methodology, induces a cluster structure in the dendrograms that are obtained with standard multivariate methodologies.

Given a set of $N$ timeseries, standard multivariate methodologies are often used to construct dendrograms that help in classifying the timeseries and reveals their hierarchical structure. Recent GNN techniques perform the same task by considering certain neural networks designed to operate on graph-structured data and learn similarity-aware embeddings starting from an initial distance measure used to construct a K-NN graph G, which serves as a structural prior. Such prior is constructed by aggregating the information about the first $k$ neighbours of each node. GNN approaches are usually complemented by clustering algorithms that aim at highlighting the presence of clusters of elements by  leveraging on the hierarchical relationships between them. 

By using empirical (section \ref{EMPres}) and surrogate data (section \ref{EMPsurr}), we have first shown that the dendrograms obtained with these two different approaches, although seemingly different to the eye, are indeed carrying the same information. Therefore, this enables us in studying the cluster structure of the dendrograms obtained with the GNN approach as a proxy of the cluster structure of the dendrograms obtained with more classical multivariate techniques. The first step in our procedure is that of partitioning the graph G by using any community detection algorithm. The membership of nodes to the obtained communities then guides the identification of the clusters within the dendrogram. This simple procedure for the identification of clusters in a dendrogram supersedes the standard prescription based on cutting the dendrogram leaves at certain values of distance that are the same for all the leaves. 

This procedure works very well for surrogate data, as those investigated in section \ref{EMPsurr}, besides the issues related to the finiteness of the simulated timeseries. In the case of empirical data the procedure is clearly less effective and the communities' membership must be intended as a guidance rather than a strict rule for dendrogram cluster detection. This should not be a surprise, given the stochastic nature of most community detection algorithms

\acknowledgements

This work is supported by the  Fondazione  ICSC, Spoke 3 Astrophysics and Cosmos Observations. National Recovery and Resilience Plan (Piano Nazionale di Ripresa e Resilienza, PNRR) Project ID CN\_00000013 "Italian Research Center on High-Performance Computing, Big Data and Quantum Computing" funded by MUR Missione 4 Componente 2 Investimento 1.4: Potenziamento strutture di ricerca e creazione di "campioni nazionali di R\&S (M4C2-19)" - Next Generation EU (NGEU). Bando a Cascata: TEcniche non Convenzionali per l’anaLisi di immagini Astrofisiche – TECLA CUP C53C22000350006


\appendix
\section{List of Stocks and metadata} \label{stocksnyse}

\begin{table} [H]
\scriptsize 
\begin{center}
\begin{adjustbox}{max width=\textwidth}
\begin{tabular}{|| c | c | c | l | l | l || c  || c | c | c | l | l | l ||}
\hline
ID &	symbol & market & economic sector & color & company name & & ID &	symbol & market & economic sector & color & company name \\ 
\hline
V01	& GE	& N	& Conglomerates	         & Orange		& General Electric                     					& &V51      & GCI     & N       & Services	    		 & Cyan    & GANNETT CO INC	\\	   
V02	& PFE	& N	& Healthcare	                 & Gray20		& PFIZER INC 			     					& &V52      & CCU     & N     &   Services	     		& Cyan    & CLEAR CHANNEL COMMUNICTNS INC \\
V03	& WMT	& N	& Services	                 & Cyan		& WAL-MART STORES INC		     			& &V53      & CAH     & N      &  Healthcare  		 &    Gray20  & CARDINAL HEALTH INC	   \\
V04	& AIG	& N	& Financial	                 & Green		& AMERICAN INTL GROUP INC              			& &V54      & SYY    &  N      &  Services	     		& Cyan    & SYSCO CORP 		   \\
V05	& IBM	& N	& Technology	                 & Red		& INTL BUSINESS MACHINES CORP   	     		& &V55      & TRB    &  N      &  Services	    		 & Cyan    & TRIBUNE COMPANY		\\   
V06	& KO	& N	& Consumer Non Cyclical	& Yellow		& COCA-COLA CO                 					& &V56      & MMC  &    N     &   Financial    		 &   Green   & MARSH   MCLENNAN COS INC	   \\
V07	& JNJ	& N	& Healthcare	                 & Gray20		& JOHNSON AND JOHNSON           	     		& &V57      & RD      & N       & Energye 	     		 & Blue    & ROYAL DUTCH PET  NEW 1.25GLDRS\\
V08	& PG	& N	& Consumer Non Cyclical	& Yellow		& PROCTER   GAMBLE CO          				& &V58      & ITW    &  N       & Capital Good 		   & LightGreen      & ILLINOIS TOOL WORKS	   \\
V09	& MRK	& N	& Healthcare	                 & Gray20		& MERCK   CO INC                	     				& &V59      & IGT     & N       & Services	     		& Cyan   &  INTL GAME TECHNOLOGY	   \\
V10	& BAC	& N	& Financial	                 & Green		& BANK OF AMERICA CORP          	     			& &V60      & AVP    &  N       & Consumer Non Cyclical   & Yellow  & AVON PRODUCTS INC  	\\   
V11	& WFC	& N	& Financial	                 & Green		& WELLS FARGO   CO NEW          	     			& &V61      & AFL     & N       & Financial      	 		& Green   & AFLAC INC  		 \\  
V12	& SBC	& N	& Services	                 & Cyan		& SBC COMMUNICATIONS INC              			& &V62      & GIS     & N       & Consumer Non Cyclical   & Yellow  & GENERAL MILLS INC  	  \\ 
V13	& FNM	& N	& Financial	                 & Green		& FANNIE MAE                    	     				& &V63      & GPS     & N      &  Services	   			  & Cyan    & GAP INC  THE	\\	   
V14	& HD	& N	& Services	                 & Cyan		& HOME DEPOT INC                	     			& &V64      & NCC   &   N     &   Financial    		   & Green   & NATIONAL CITY CORP 	\\   
V15	& PEP	& N	& Consumer Non Cyclical	& Yellow		& PEPSICO INC                  					& &V65      & SO      & N      &  Utilities   			    & Magenta & SOUTHERN CO		\\   
V16	& LLY	& N	& Healthcare	                 & Gray20		& LILLY ELI   CO                	    				& &V66      & GD      & N       & Capital Good   	 & LightGreen      & GENERAL DYNAMICS CORP	  \\ 
V17	& BUD	& N	& Consumer Non Cyclical	& Yellow		& ANHEUSER BUSCH COS INC      				& &V67      & STI     & N      &  Financial       		& Green   & SUNTRUST BANKS INC 	   \\
V18	& ABT	& N	& Healthcare	                 & Gray20		& ABBOTT LABORATORIES           	     			& &V68      & IP      & N       & Basic Materials 		& RedViolet       & INTERNATIONAL PAPER CO	  \\ 
V19	& BMY	& N	& Healthcare	                 & Gray20		& BRISTOL MYERS SQUIBB COMPANY  	        & &V69      & LEH     & N      &  Financial      		 & Green   & LEHMAN BROTHERS HOLDINGS	\\   
V20	& AXP	& N	& Financial	                 & Green		& AMERICAN EXPRESS COMPANY      	     		& &V70      & BAX    &  N     &   Healthcare  		 &    Gray20  & BAXTER INTERNATIONAL INC	   \\
V21	& MER	& N	& Financial	                 & Green		& MERRILL  LYNCH   CO INC       	     			& &V71      & S       & N       & Services	    		 & Cyan    & SEARS ROEBUCK CO		  \\ 
V22	& MDT	& N	& Healthcare	                 & Gray20		& MEDTRONIC INC                 	     				& &V72      & PNC     & N      &  Financial       		& Green   & PNC FINL SVCS GRP INC THE     \\
V23	& UTX	& N	& Conglomerates	         & Orange		& UNITED TECHNOLOGIES CORP      	     		& &V73      & PGR    &  N     &   Financial       		& Green   & PROGRESSIVE CORP		\\   
V24	& BLS	& N	& Services	                 & Cyan		& BELLSOUTH CORPORATION                		& &V74      & UNP    &  N      &  Transportation	  & Brown   & UNION PACIFIC CORPORATION   \\       
V25	& ONE	& N	& Financial	                 & Green		& BANK ONE CORP                        				& &V75      & MEL     & N      &  Financial       		& Green   & MELLON FINANCIAL CORP	      	\\		     
V26	& TYC	& N	& Conglomerates	         & Orange		& TYCO INTERNATIONAL LTD  NEW          		& &V76      & GDT     & N      &  Healthcare     		 & Gray20  & GUIDANT CORP		       \\ 	      
V27	& TXN	& N	& Technology	                  & Red		& TEXAS INSTRUMENTS                    			& &V77      & PPG     & N      &  Basic Materials 		& RedViolet      &  PPG INDUSTRIES INC \\	         
V28	& G		& N	& Consumer Non Cyclical	 & Yellow		& GILLETTE CO                  					& &V78      & DUK     & N       & Utilities      		 & Magenta & DUKE ENERGY CORPORATION	  \\     		    
V29	& DD	& N	& Basic Materials	         & RedViolet	& DU PONT DE NEMOURS E I  CO   			& &V79      & NEM     & N      &  Basic Materials 		& RedViolet       & NEWMONT MINING CORP  HOLDING C \\
V30	& DIS	& N	& Services	                  & Cyan		& WALT DISNEY CO-DISNEY COMMON         		& &V80      & NOC     & N      &  Capital Good    		& LightGreen      & NORTHROP GRUMMAN CP  HLDG CO  \\
V31	& LOW	& N	& Services	                  & Cyan		& LOWES COMPANIES INC                  			& &V81      & DE      & N       & Capital Good  			  & LightGreen      & DEERE   CO 		 \\  
V32	& BA		& N	& Capital Good	                  & LightGreen	& BOEING CO                    					& &V82      & OMC     & N      &  Services			     & Cyan   &  OMNICOM GROUP INC  	   \\
V33	& FRE	& N	& Financial	                  & Green		& FREDDIE MAC D/B/A VOTING             			& &V83      & CA      & N       & Technology    			 &  Red     & COMPUTER ASSOCIATES INTL INC  \\
V34	& MCD	& N	& Services	                  & Cyan		& MCDONALDS CORP                       			& &V84      & SLE    &  N       & Consumer Non Cyclical   & Yellow  & SARA LEE CORP\\		   
V35	& DOW	& N	& Basic Materials	         & RedViolet	& DOW CHEMICAL CO              				& &V85      & ADI     & N       & Technology  			   &  Red     & ANALOG DEVICES INC 	\\   
V36	& GM	& N	& Consumer Cyclical	         & Tan		& GENERAL MOTORS CORP          				& &V86      & BBY    &  N      &  Services	 		    & Cyan    & BEST BUY CO INC		   \\
V37	& ALL	& N	& Financial	                  & Green		& ALLSTATE CORP  THE                   			& &V87      & KR     & N       & Services	 	 	   & Cyan    & KROGER CO  		\\   
V38	& WAG	& N	& Services	                  & Cyan		& WALGREEN COMPANY                     			& &V88      & SCH     & N     &   Financial 	  	    & Green   & SCHWAB CHARLES CORP	\\   
V39	& FDC	& N	& Technology	                  & Red		& FIRST DATA CORP                      				& &V89      & OXY     & N     &   Energye 			& Blue    & OCCIDENTAL PETROLEUM CORP     \\
V40	& CL		& N	& Consumer Non Cyclical	& Yellow		& COLGATE-PALMOLIVE CO         				& &V90      & BNI   &   N       & Transportation   		& Brown   & BURLINGTON NRTHRN SANTA FE COM\\
V41	& SLB	& N	& Energye	                          & Blue		& SCHLUMBERGER LTD                             		& &V91      & K      &  N       & Consumer Non Cyclical   & Yellow  & KELLOGG CO 		\\   
V42	& SGP	& N	& Healthcare	                  & Gray20		& SCHERING PLOUGH CORP                 			& &V92      & CI      & N       & Financial       			& Green   & CIGNA CORP \\		   
V43	& BK		& N	& Financial	                  & Green		& BANK OF NEW YORK INC                 			& &V93      & GDW  &    N     &   Financial    			   & Green   & GOLDEN WEST FINANCIAL CORP    \\
V44	& CAT	& N	& Capital Good	                 & LightGreen	& CATERPILLAR INC              					& &V94      & HDI     & N       & Consumer Cyclical      	 & Tan     & HARLEY DAVIDSON INC	   \\
V45	& KMB	& N	& Basic Materials	         & RedViolet	& KIMBERLY CLARK CORP          				& &V95      & DHR     & N      &  Technology      		& Red     & DANAHER CORP		\\   
V46	& MOT	& N	& Technology	                  & Red		& MOTOROLA INC                         				& &V96      & INTC    & T       & Technology      		& Red     & Intel Corporation \\
V47	& KRB	& N	& Financial	                  & Green		& M B N A CORP                         				& &V97      & CSCO   &  T     &   Technology    		  & Red     & "Cisco Systems, Inc. "\\
V48	& EMR	& N	& Conglomerates	          & Orange	& EMERSON ELECTRIC CO                  			& &V98      & SUNW  &   T     &   Technology   		  &  Red     & "Sun Microsystems, Inc. "\\
V49	& BSX	& N	& Healthcare	                  & Gray20		& BOSTON SCIENTIFIC CORP               			& &V99      & MSFT   &  T       & Technology    		  & Red     & Microsoft Corporation \\
V50	& EMC	& N	& Technology	                  & Red		& EMC CORPORATION               	     			& &V100    & ORCL  &   T      &  Technology   		   & Red    &  Oracle Corporation \\
\hline
\end{tabular}
\end{adjustbox}

\end{center}
\caption{List of Stocks. For each stock we report: its ID (column 1), the stock ticker symbol (column 2), its economic sector (column 4), the color associated to the economic sector (column 5) and the company full name (column 6). The third colum reports the market venue where the stock was traded. In the NYSE Trade and Quote (TAQ) database, N represents the New York Stock Exchange (NYSE), while T identifies the NASDAQ market.} \label{app1}
\end{table}

\section{Empirical data: inside each community} \label{EMPressubcomm}

\begin{figure}[H]
\begin{center} 
             {\includegraphics[scale = 0.15]{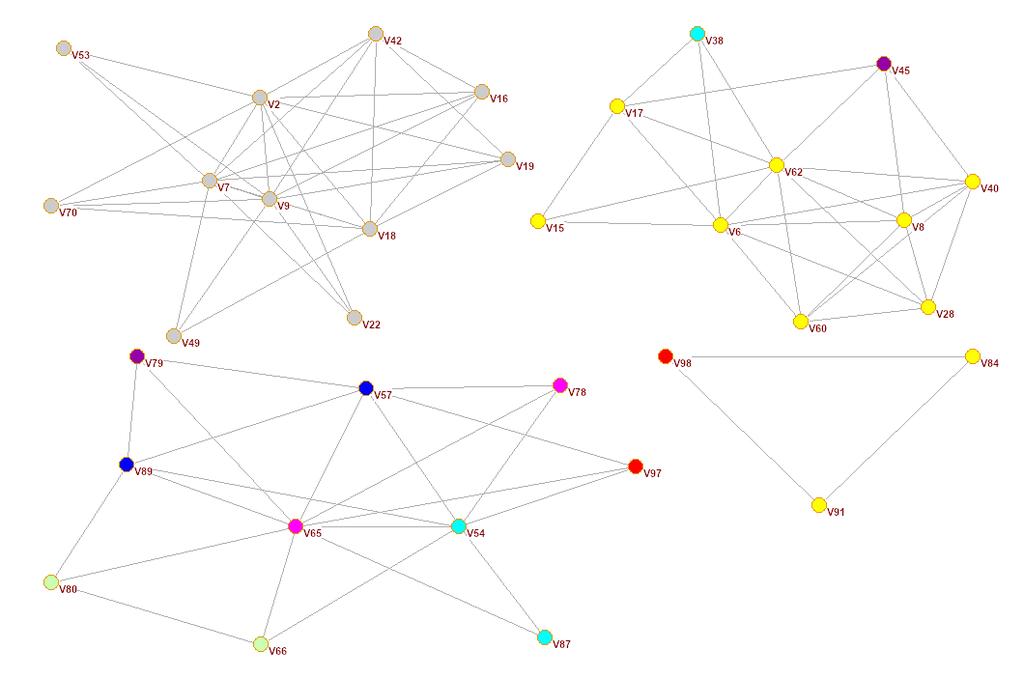} \includegraphics[scale = 0.95]{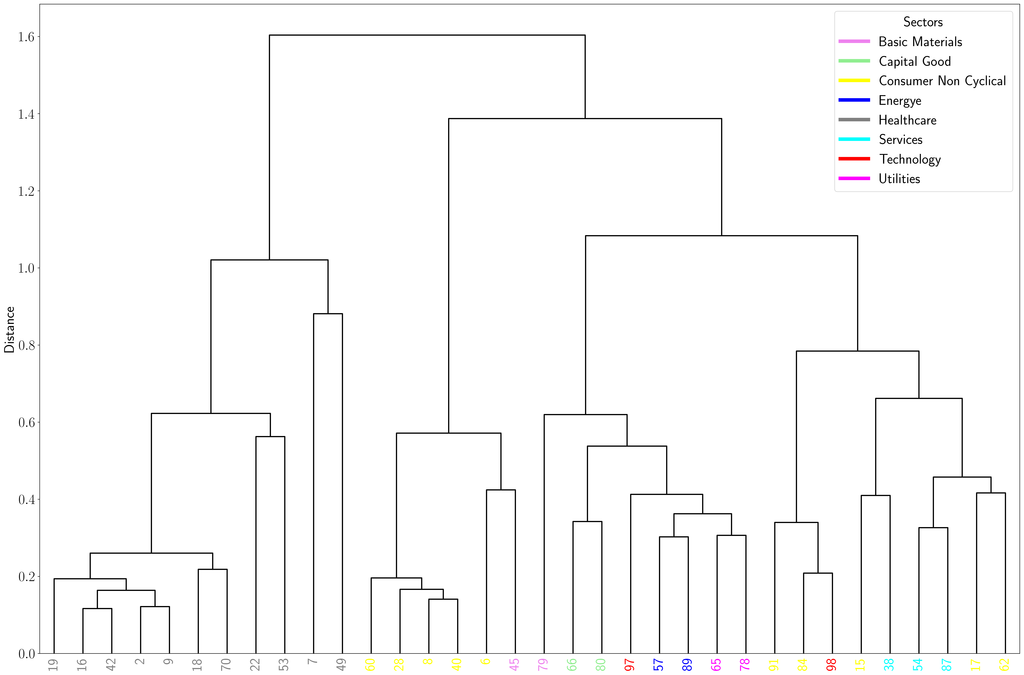} }\\
             {\includegraphics[scale = 0.15]{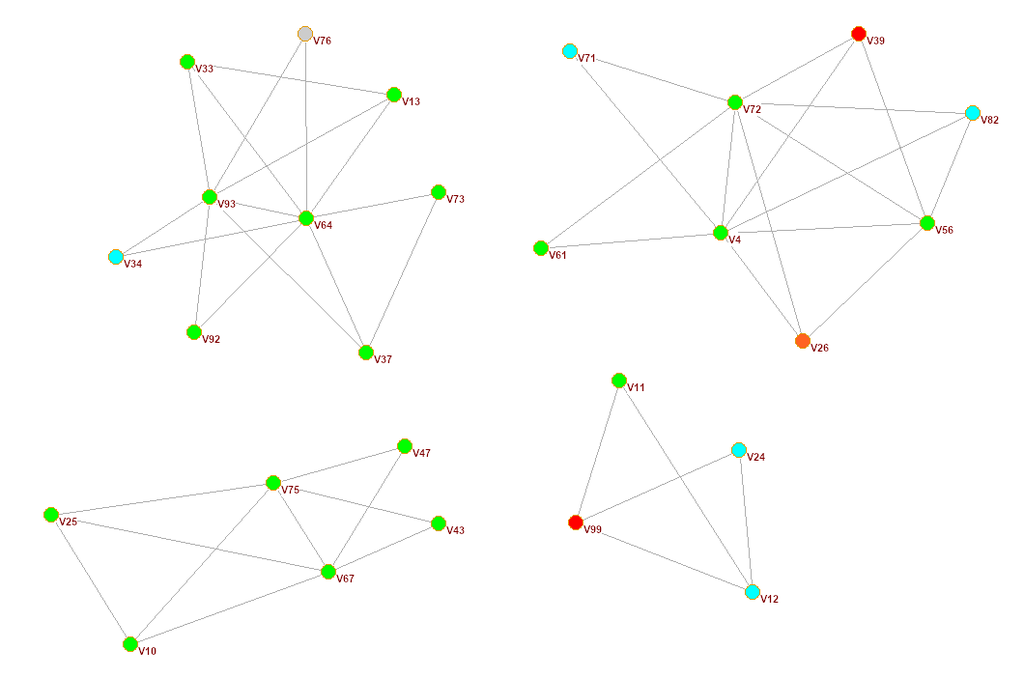} \includegraphics[scale = 0.95]{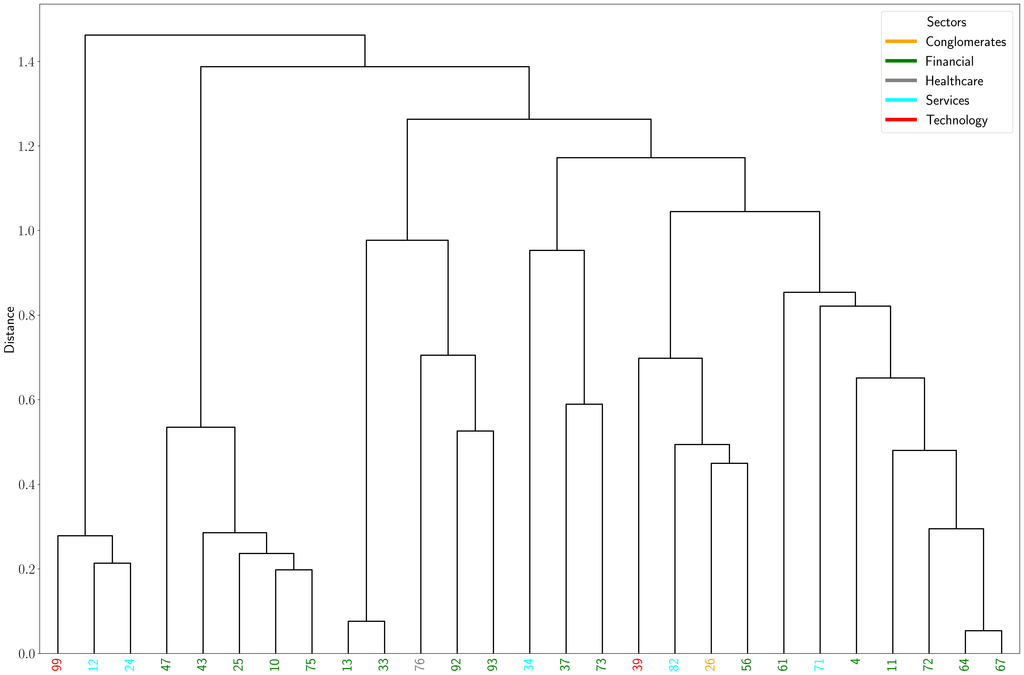} }\\
             {\includegraphics[scale = 0.15]{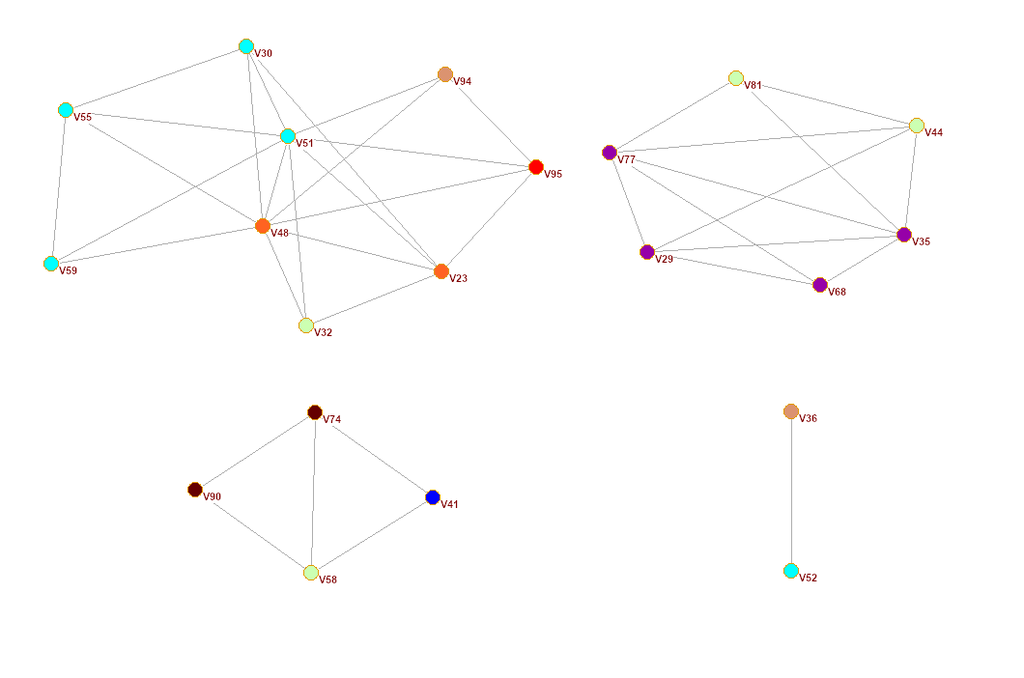} \includegraphics[scale = 0.95]{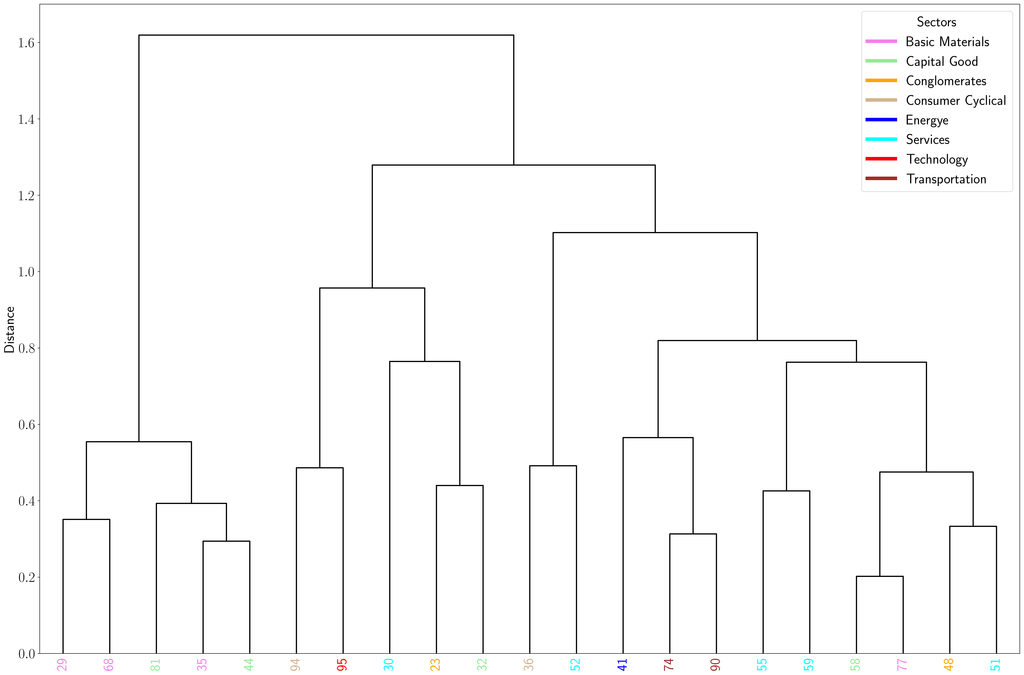} }\\
             {\includegraphics[scale = 0.15]{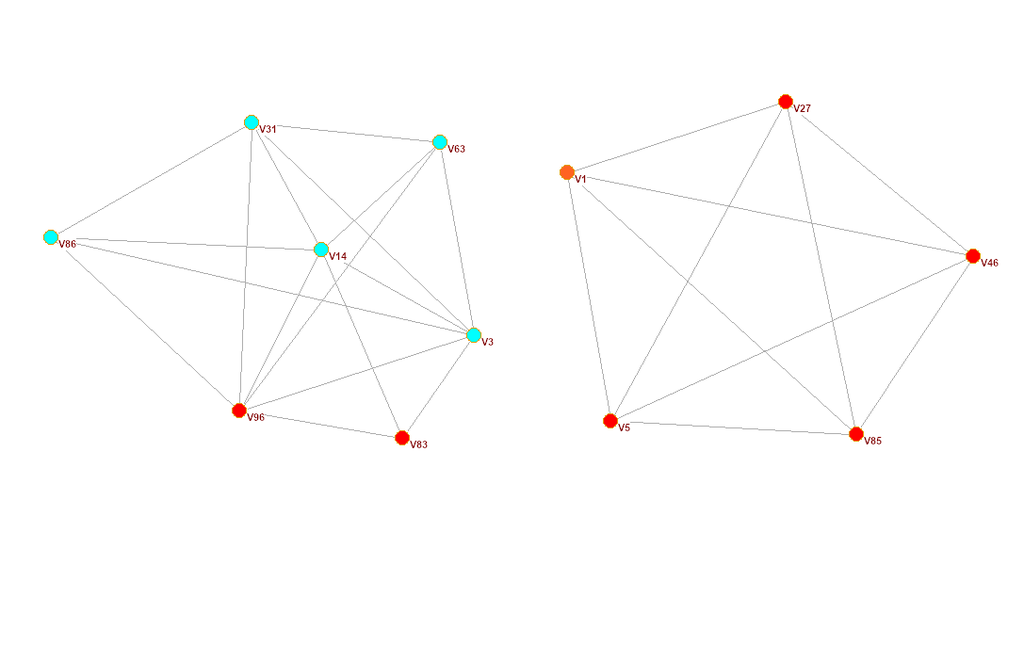} \includegraphics[scale = 0.95]{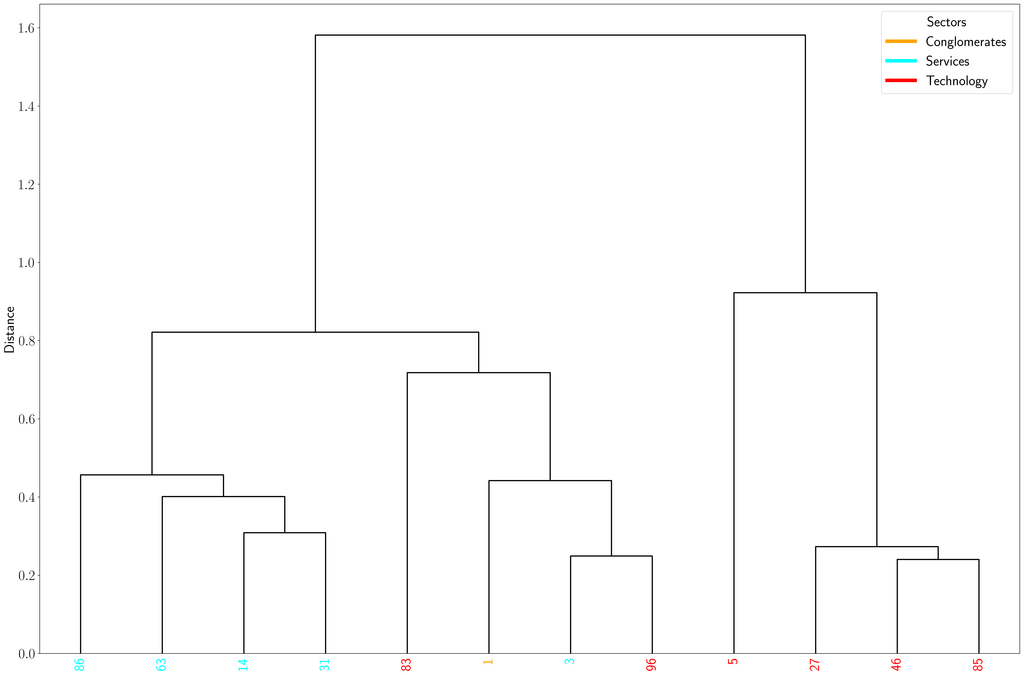} }\\
             {\includegraphics[scale = 0.15]{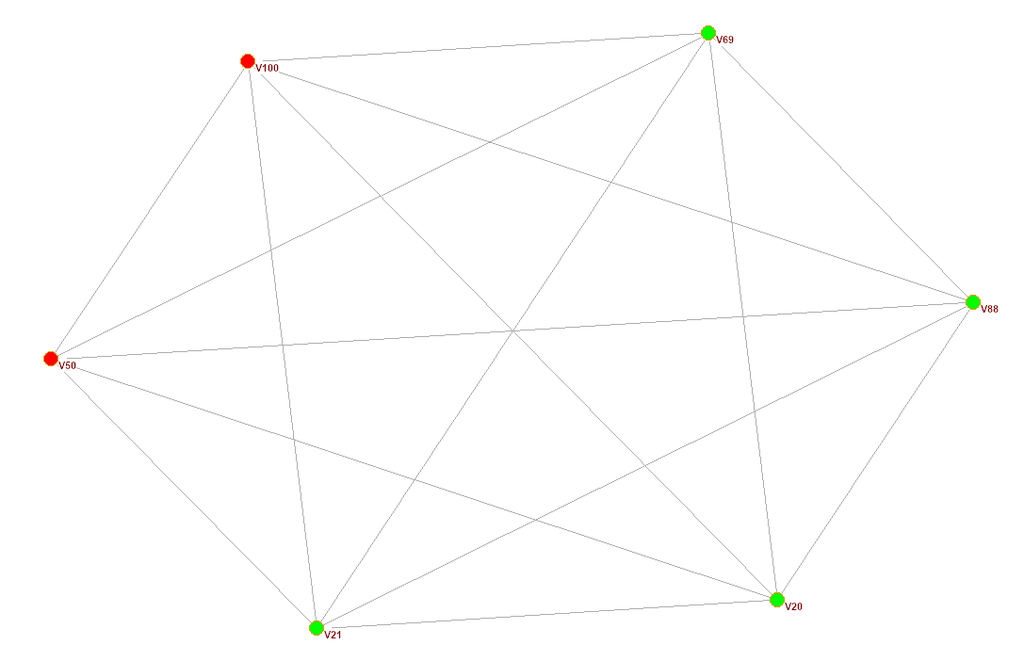} \includegraphics[scale = 0.95]{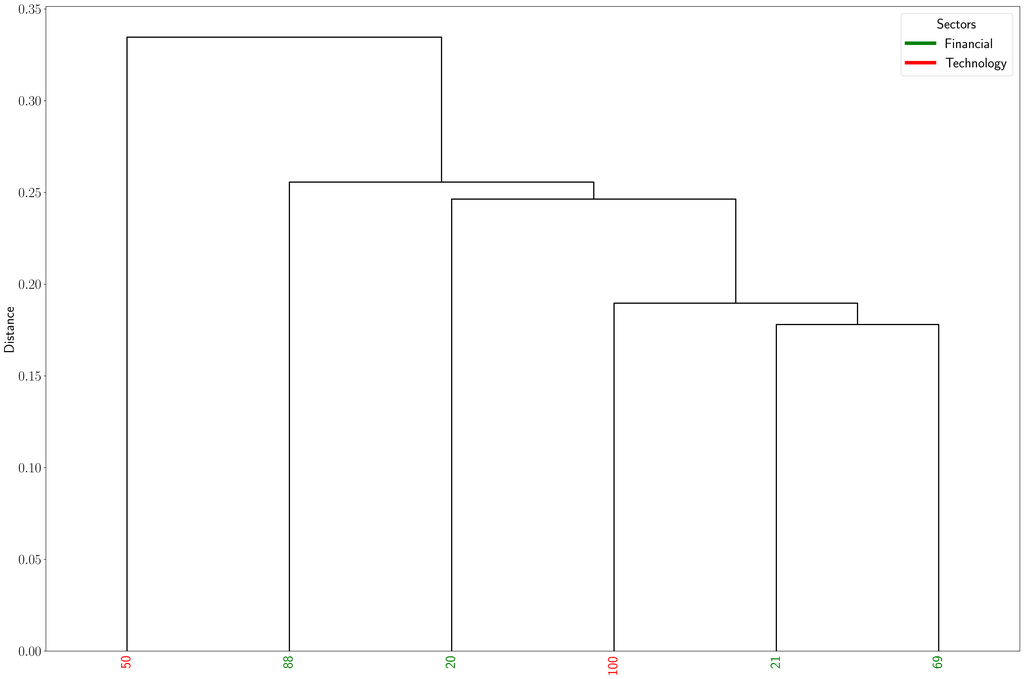} } 
             \caption{(Color online) For each of the communities of the G network shown in Fig. \ref{GNNHT}, in the left panels we show the sub-communities of the KNN graph ${G_{comm,}}_i$ which serves as a structural prior and is constructed by aggregating the information about the first K neighbours of each node inside the i-th community. Each ${G_{comm,}}_i$ partitioned according to the community detection algorithm of Ref. \cite{leiden}. In the right panels we show the dendrograms obtained by applying the ALCA methodology to such networks.}   \label{empGNNnetCOMM} 
\end{center}
\end{figure}

The procedure illustrated in section \ref{results} can be iterated inside each of the communities of the G network, see Fig. \ref{GNNHT}. Specifically, we have considered the nodes inside each of the five communities and starting from the timeseries associated to these nodes we have considered the GNN approach. Therefore for each community we have a K-NN graph ${G_{comm,}}_i$ which serves as a structural prior and is constructed by aggregating the information about the first K neighbours of each node inside the i-th community. In the right panel of Fig. \ref{empGNNnetCOMM} we show the dendrogram obtained by applying the ALCA methodology to such networks. In the left panel we show the ${G_{comm,}}_i$ partitioned according to the community detection algorithm of Ref. \cite{leiden}. Also in this case the community structure of the networks shown in the left panels is rather well reproduced in the cluster structure of the dendrograms shown in the right panels. However, one can also observe that the dendrograms associated to the five communities of $G$ are qualitatively similar to the portions of the dendrogram associated to the five communities shown in the right panel of Fig. \ref{GNNHT}. This suggests that not only the cluster structure of the dendrogram can be induced by the community structure of the G network, but also the hierarchical structure of the dendrogram can be exploited by iterating the GNN procedure for each of the communities of the G network.

It is worth mentioning that iterating the GNN procedure inside each community involves the construction of several priors: the G prior relative to the entire set of timeseries and the ${G_{comm}}_i$ priors relative to the timeseries of the nodes belonging to the same community of the G network. One can explicitely check that this is not equivalent to the procedure when one starts from a unique prior G, partition this network into different communities and then applies again the community detection algorithm inside each community.



\bibliographystyle{IEEEtran}
%

\end{document}